\documentclass[a4paper,11pt]{article}
\pdfoutput=1 % if your are submitting a pdflatex (i.e. if you have
\usepackage{jheppub} 
\usepackage[T1]{fontenc}

\usepackage[final]{showkeys} %change for \usepackage[final]{showkeys} for the final version

\usepackage{physics}
\usepackage{amsmath}

\newcommand{\by}{{\bar{y}}}
\newcommand{\bz}{{\bar{z}}}
\newcommand{\dalpha}{{\dot{\alpha}}}
\newcommand{\dbeta}{{\dot{\beta}}}

\renewcommand{\dd}{{\mathrm{d}}}

\title{\boldmath Self-Dual Higher-Spin Holography\\ on Squashed Spheres}

\author{Felipe Diaz}
\affiliation{Facultad de Ingenier\'ia, Universidad San Sebasti\'an, Santiago 8420524, Chile}

\emailAdd{felipe.diaz@uss.cl}

\abstract{We show that squashing the conformal boundary can generate nontrivial higher-spin Weyl curvatures in four-dimensional self-dual higher-spin gravity, even when the corresponding gauge connections are consistently truncated.
Using the reduced equations of Didenko and Korybut, we consider the regular Euclidean Taub--NUT-AdS filling of the squashed three-sphere and obtain the exact nonlinear scalar response for both admissible boundary quantizations.
Comparing with the free and critical $O(N)$ vector models at large $N$, we identify a universal relation between the scalar responses in the two quantizations and isolate normalization-independent observables that distinguish the self-dual theory from conventional vector-model holography.
At quadratic order in the squashing, we explicitly reconstruct the induced positive-helicity spin-two and spin-four Weyl curvatures and derive a selection rule excluding a direct contribution from the spin-four curvature to the homogeneous scalar response at cubic order.
Finally, we discuss the implications of these results for a possible parity-even completion and for the holographic interpretation of the self-dual theory.
}

\begin{document} 
\maketitle
\flushbottom

%%%%%%%%%%%%%%%%%%%%%
%%%%%%%%%%%%%%%%%%%%%
%%%%%%%%%%%%%%%%%%%%%

\section{Introduction}
\label{sec:intro}
Higher-spin gravity provides an interesting setting in which to explore holography beyond the supergravity approximation. 
Remarkably, some of the underlying ideas were already anticipated in the work of Bergshoeff, Salam, Sezgin and Tanii \cite{Bergshoeff:1988jm}, who studied the spectrum of the supermembrane on AdS$_4\times S^7$ and identified a connection between boundary supersingletons \cite{Flato:1978qz} and an infinite tower of massless higher-spin states. These early developments preceded the modern AdS/CFT correspondence \cite{Maldacena:1997re,Witten:1998qj,Gubser:1998bc} and were followed by further investigations into the connections between higher-spin theories, tensionless strings, and boundary conformal field theories \cite{Sundborg:2000wp,Mikhailov:2002bp,Sagnotti:2003qa,Engquist:2005yt,Engquist:2007vj,Engquist:2007pr,Fotopoulos:2010ay}.
Higher-spin holography was subsequently developed in several directions, including the AdS$_4/$CFT$_3$ correspondence with vector models \cite{Sezgin:2002rt,Klebanov:2002ja} and the AdS$_3/$CFT$_2$ duality involving $\mathcal W_N$ minimal models \cite{Gaberdiel:2010pz,Gaberdiel:2012uj, Gaberdiel:2014cha,Eberhardt:2019ywk}. 

The minimal type-A Vasiliev theory on AdS$_4$ \cite{Vasiliev:1990en,Vasiliev:1992av,Vasiliev:2003ev}, which describes a parity-even scalar coupled to an infinite tower of massless gauge fields of even spin, was conjectured to be dual to the singlet sector of the three-dimensional $O(N)$ vector model at large $N$, with bulk coupling of order $1/N$ \cite{Sezgin:2002rt,Klebanov:2002ja}. 
The conserved currents $J_s\sim \varphi^a\partial^s\varphi^a$ are dual to the massless spin-$s$ fields, and the singlet $\varphi^a\varphi^a$ is dual to the bulk scalar $\phi$, whose two admissible boundary conditions, $\Delta=1$ and $\Delta=2$, correspond, respectively, to the free and critical fixed points. The correspondence has been tested at the level of three-point functions \cite{Giombi:2009wh, Giombi:2010vg} and one-loop free energies \cite{Giombi:2013fka}, and its robustness is explained by the fact that unbroken higher-spin symmetry fixes the boundary correlators to those of a free theory \cite{Maldacena:2011jn}. 
For a general phase, the bulk theory breaks parity, and the duality extends to Chern--Simons theories coupled to vector matter \cite{Aharony:2011jz,Chang:2012kt}.

An interesting development in this direction is the study of chiral higher-spin gravities, in which the interactions are restricted to a single chiral sector \cite{Ponomarev:2016lrm,Ponomarev:2017nrr,Skvortsov:2018jea,Skvortsov:2020wtf,Krasnov:2021nsq,Skvortsov:2022syz,Sharapov:2022awp,Sharapov:2022faa, Tsulaia:2022csz}. 
These theories have attracted renewed attention in connection with chiral limits and subsectors of Chern--Simons matter theories \cite{Skvortsov:2018uru,Jain:2024bza,Aharony:2024nqs}, as well as recent developments in self-dual holography \cite{Skvortsov:2026gtq,Skvortsov:2026ofl,Sharma:2025ntb}.
While the precise holographic description of self-dual higher-spin gravity remains an open question, these developments suggest that its restricted interaction structure may admit a simpler boundary interpretation.

%%%%%%%

Much of our understanding of higher-spin holography comes from perturbative calculations around the AdS vacuum. It is therefore interesting to explore how the nonlinear interactions behave on more general gravitational backgrounds, particularly when the geometry of the conformal boundary is deformed. Important progress in this direction has been made through the construction of exact solutions to Vasiliev's equations, including higher-spin black holes, generalized type D configurations, and cosmological backgrounds \cite{Sezgin:2005pv,Iazeolla:2007wt,Didenko:2009td,Iazeolla:2011cb,Sundell:2016mxc,Iazeolla:2017vng,Aros:2017ror} (see \cite{Iazeolla:2017dxc} for a review). Nevertheless, extracting the individual spacetime fields and understanding the holographic interpretation of these solutions remain challenging. In particular, it would be interesting to understand which higher-spin degrees of freedom are generated by a deformation involving only the gravitational sector, without introducing independent higher-spin sources.

More recently, chiral higher-spin theories have provided new opportunities to construct nontrivial solutions with a restricted field content. Skvortsov and Yin showed that the BPST instanton is an exact solution of chiral higher-spin theory developed in \cite{Sharapov:2022awp,Sharapov:2022faa}, in which the instanton sources a scalar and an opposite-helicity spin-one field without exciting higher-spin fields \cite{Skvortsov:2024rng}. They also investigated higher-spin configurations on Taub--NUT backgrounds \cite{Skvortsov:2025ohi}. 

A related simplification was found by Didenko and Korybut \cite{Didenko:2026apw}, who showed that the self-dual sector of higher-spin gravity admits a consistent truncation of the gauge connections to spins one and two, while the master zero-form retains an infinite tower of higher-spin Weyl curvatures. 
This remarkable structure makes it possible to investigate how nontrivial gravitational backgrounds source higher-spin fields without having to solve for an infinite tower of gauge connections.

A natural setting in which to explore these questions is the squashed three-sphere, also known as the Berger sphere, which admits a regular self-dual Taub--NUT-AdS filling \cite{Pedersen:1986vup,Hitchin:1995hxv}. These geometries have been extensively studied in holography \cite{Chamblin:1998pz,Zoubos:2002cw,Zoubos:2004qm,Hartnoll:2005yc,Bobev:2016sap}. In particular, the homogeneity of the squashed sphere makes it possible to study the response to a boundary metric deformation while retaining enough symmetry to perform explicit bulk and boundary calculations.

In this work, we study the Didenko--Korybut system on this gravitational background. We show that the gravitational Weyl tensor sources a scalar whose response can be obtained exactly for both admissible boundary quantizations. We then compare this result with the free and critical $O(N)$ vector models at large $N$. While part of the response is fixed by conformal covariance, the nonlinear coefficients distinguish the two theories. In particular, at fixed boundary volume, we obtain the relative cubic coefficient $5/7$ in the bulk, compared with $533/21-5\pi^2/2$ in the vector models.

We also determine the higher-spin Weyl curvatures generated by the gravitational deformation. At quadratic order in the squashing, we obtain positive-helicity spin-two and spin-four components and show that symmetry excludes a direct contribution from the induced spin-four sector to the homogeneous scalar response at cubic order, under the assumptions discussed in the text. The spin-two sector remains a possible source of corrections in a parity-even completion. These results provide concrete predictions for investigating the holographic interpretation of the self-dual theory.

The paper is organized as follows. In \autoref{Sec:SelfDualReduction}, we review the self-dual higher-spin equations. In \autoref{Sec:TNUT}, we obtain the exact scalar response on Taub--NUT-AdS and compare it with the free and critical $O(N)$ vector models in \autoref{Sec:O(N)}. The higher-spin fields induced by the squashing are studied in \autoref{Sec:InducedHSField}, while \autoref{Sec:BeyondSD} explores possible corrections in the parity-even theory. We conclude in \autoref{Sec:Conclusions} with a discussion of the holographic implications and future directions.

%%%%%%%%%%%%%%%%%%%%%
%%%%%%%%%%%%%%%%%%%%%
%%%%%%%%%%%%%%%%%%%%%

\section{Self-dual higher-spin gravity}\label{Sec:SelfDualReduction}
Four-dimensional Vasiliev theory \cite{Vasiliev:1990en, Vasiliev:1990vu, Vasiliev:1992av,Vasiliev:2003ev} (see \cite{Vasiliev:1999ba,Bekaert:2004qos,Bekaert:2010hw,Didenko:2014dwa} for reviews) is written in terms of two pairs of commuting twistor variables
\begin{align}
    Y = (y_\alpha,\by_{\dot\alpha})~,\qquad Z = (z_\alpha,\bz_{\dot\alpha})~, \qquad \alpha,\dalpha =1,2~,
\end{align}
spanning a noncommutative fibre over each spacetime point, and whose products are defined by a noncommutative associative star product
\begin{align}
    (f\star g)(Y;Z) = \int \frac{\dd^4U \dd^4V}{(2\pi)^4}e^{iU_A V^A} f(Y+U;Z+U)g(Y+V;Z-V)~,
\end{align}
forming the algebra 
\begin{align}
    [Y^A,Y^B]_\star = - [Z^A,Z^B]_\star = 2i \epsilon^{AB}~,\qquad [Y^A,Z^B]_\star=0~, \qquad \epsilon^{AB} = \begin{pmatrix} \epsilon^{\alpha\beta} & 0 \\ 0 & \epsilon^{\dalpha\dbeta}\end{pmatrix}~.
\end{align}

The system is built in terms of master fields, which are functions of spacetime and the $Y$ and $Z$ oscillators. 
The expansion in the $Y$ oscillators organizes the fields according to their Lorentz representations. After eliminating the auxiliary $Z$-dependence and fixing the appropriate gauge, the resulting coefficients encode the spacetime higher-spin fields.
In the one-form sector these are the frame-like gauge potentials, and in the zero-form sector they are the Weyl tensors together with all their on-shell derivatives. 
In particular, oscillator bilinears generate the AdS algebra $\mathfrak{so}(3,2)\simeq\mathfrak{sp}(4,\mathbb R)$, while higher even degrees extend it to the higher-spin algebra \cite{Fradkin:1987ks}.\footnote{Here we use Lorentzian conventions. The Euclidean real form relevant for the solutions considered below is $\mathfrak{so}(4,1)$, and therefore both share the same complexification $\mathfrak{sp}(4,\mathbb C)$.}
The $Z$ oscillators play a different role as the dependence of the fields on them is auxiliary. 

The main ingredients are the master connection 
\begin{align}
    \widehat{\cal A} = \dd x^\mu \widehat{W}_\mu(Y;Z|x)+\dd Z^A \widehat{V}_A(Y;Z|x)~, 
\end{align}
and a twisted-adjoint zero-form $\widehat\Phi(Y;Z|x)$, both differential forms valued in the oscillator algebra. 
Writing $\widehat{\dd} := \dd_x + \dd_Z$~, with $\dd_x = \dd x^\mu \partial_\mu$ and $\dd_Z = \dd z^\alpha\frac{\partial}{\partial z^\alpha} +\dd\bar z^{\dot\alpha} \frac{\partial}{\partial\bar z^{\dot\alpha}}$, we define 
\begin{align}
    \widehat{F} :={} \widehat{\dd} \widehat{\cal A} + \widehat{\cal A}\star \widehat{\cal A}~, \qquad \widehat{D}_\pi \widehat\Phi := \widehat{\dd}\widehat\Phi + \widehat{\cal A}\star \widehat{\Phi} - \widehat\Phi\star \pi(\widehat{\cal A})~,
\end{align}
where the involution $\pi$ reverses the undotted oscillators
\begin{align}
    \pi[f(y,\by;z,\bz)] = f(-y,\by;-z,\bz)~,\qquad \pi^2 = 1~,
\end{align}
being an automorphism of the higher-spin algebra, preserving the star product $\pi(f\star g) = \pi(f)\star\pi(g)$~. 
We shall also use its dotted counterpart $\bar\pi$, defined by
\begin{align}
\bar\pi\big[f(y,\by;z,\bz)\big]
    = f(y,-\by;z,-\bz)~,
    \qquad \bar\pi^2=1~.
\end{align}

The curvature $\widehat F$ takes values in the adjoint representation of the higher-spin algebra, whereas the zero-form $\widehat\Phi$ belongs to the twisted-adjoint representation. In order for the zero-form to source the gauge curvature, we therefore need a way to construct
adjoint-valued combinations from it. 
This is achieved by introducing the inner Klein operators $\kappa$ and $\bar\kappa$, which implement the involutions through star-product conjugation,
\begin{align}
\kappa\star f\star\kappa &= \pi(f)~, & \bar\kappa\star f\star\bar\kappa &= \bar\pi(f)~, \nonumber\\ \kappa\star\kappa &= 1~, & \bar\kappa\star\bar\kappa &= 1~.
\end{align}
In the normal-ordering convention, they are realized as the regular elements
\begin{align}
\kappa &= \exp(iy^\alpha z_\alpha)~, & \bar\kappa &= \exp(i\by^{\dot\alpha}\bz_{\dot\alpha})~,
\end{align}
while in the Weyl ordering, their symbols become distributional and are represented by delta functions on the extended twistor space \cite{Iazeolla:2017dxc, DeFilippi:2021xon},
\begin{align}
    \kappa_{\rm W} = (2\pi)^2\delta^2(y)\delta^2(z)~,\qquad \bar\kappa_{\rm W} = (2\pi)^2\delta^2(\by)\delta^2(\bar{z})~.
\end{align}
In particular, $\widehat\Phi\star\kappa$ transforms in the adjoint representation. As we shall see below, these operators enter the nonlinear interactions of Vasiliev's equations.

With these ingredients, the four-dimensional Vasiliev equations
take the compact form
\begin{align}
    \widehat{F} + \widehat\Phi \star \widehat{J} = 0~,\qquad \widehat{D}_\pi \widehat\Phi = 0~,
\end{align}
where the interaction two-form is given by
\begin{align}
\widehat J =-\frac{i\eta}{4} \dd z^\alpha\wedge \dd z_\alpha \kappa-\frac{i\bar\eta}{4} \dd \bz^{\dot\alpha}\wedge \dd \bz_{\dot\alpha}
      \bar\kappa~,
\end{align}
with the complex parameters $\eta$ and $\bar\eta$ controlling the two chiral interaction sectors.
In Lorentzian signature they are complex conjugates, while in Euclidean signature they can be independently real. The parity-even type-A model corresponds to $\eta=\bar\eta=1$ in this normalization \cite{Iazeolla:2007wt}.

We work in the bosonic sector, imposing the projection $\pi\bar\pi(f)=f$ on the master differential forms and the involutions are extended to the auxiliary differentials according to
\begin{align}
\pi(\dd z^\alpha)=-\dd z^\alpha~,\qquad \pi(\dd \bar z^\dalpha)=\dd \bar z^\dalpha ~,\qquad
\bar\pi(\dd z^\alpha)=\dd z^\alpha~, \qquad \bar\pi(\dd \bar z^\dalpha)=-\dd \bar z^\dalpha~,
\end{align}
and, in this sector, the two-form $\widehat J$ is closed and twisted-central,
\begin{align}
    \widehat \dd\widehat J=0~,
    \qquad
    f\star\widehat J
    =\widehat J\star\pi(f)~.
\end{align}
These properties ensure the consistency of
the field equations. In particular, the Bianchi identity
for $\widehat F$ is compatible with the twisted-adjoint
equation for $\widehat\Phi$, since
\begin{align}
    \widehat D_{\rm ad} (\widehat\Phi\star\widehat J) = (\widehat D_\pi\widehat\Phi) \star\widehat J~,
\end{align}
where $\widehat D_{\mathrm{ad}}$ denotes the covariant
derivative in the adjoint representation, acting on a
differential $p$-form $\widehat X$ as $\widehat D_{\mathrm{ad}}\widehat X = \widehat{\dd}\widehat X + \widehat{\mathcal A}\star\widehat X - (-1)^p\widehat X\star\widehat{\mathcal A}$~.
The system therefore defines a Cartan-integrable, or unfolded, free differential algebra on the extended space of spacetime and auxiliary oscillators \cite{Vasiliev:1988xc, Vasiliev:1992gr}.

An important feature of these equations is that the additional coordinates $Z$ do not describe independent spacetime degrees of freedom. Instead, the equations along the auxiliary directions determine the $Z$-dependence of the master fields in terms of their spacetime data. 
Solving these constraints leads to an interacting system for fields depending only on the oscillators $Y$.

To recover spacetime fields, one thus solves the constraints involving $\dd_Z$ with data at $Z=0$~. This can be implemented perturbatively by introducing
a homotopy operator for $\dd_Z$. For a regular differential
form $f(Z,dZ)$, we define
\begin{align}
    \Delta_Z f
    =\int_0^1\frac{\dd t}{t}\,
    Z^A\frac{\partial}{\partial(dZ^A)}
    f(tZ,t\,dZ)~,
\end{align}
which satisfies
\begin{align}
    \dd_Z\Delta_Z+\Delta_Z\dd_Z
    =1-\mathsf P_0~,
\end{align}
where the operator $\mathsf P_0$ projects onto the $Z$-independent zero-form component. Thus, up to $\dd_Z$-exact terms, the homotopy reconstructs the $Z$-dependence from the data at $Z=0$. 

The homotopy resolution is not unique, and different prescriptions may lead to different representations of the resulting spacetime interaction vertices \cite{Vasiliev:2015wma,Vasiliev:2017cae,Gelfond:2018vmi,Didenko:2018fgx, Gelfond:2019tac}. 
Although these representations may be formally related by field redefinitions, the latter need not preserve locality. In particular, suitable shifted homotopies can considerably improve the derivative structure of the interactions and lead to spin-local vertices \cite{Didenko:2019xzz,Didenko:2020bxd,Didenko:2022qga}. 
The relation between the unfolded master fields and the conventional Fronsdal formulation, as well as the locality of the resulting spacetime interactions, has been studied from several complementary perspectives \cite{Iazeolla:2008ix,Skvortsov:2009nv,Skvortsov:2015lja, Boulanger:2015ova,DeFilippi:2019jqq, Bychkov:2021zvd, DeFilippi:2021xon}.

Having perturbatively reconstructed the dependence on the auxiliary oscillators $Z$, one can substitute the resulting master fields into the spacetime components of Vasiliev's equations and evaluate them at the origin of twistor space $Z=0$. 
Since the star product involves derivatives with respect to the auxiliary oscillators, the $Z$-dependent corrections contribute to the spacetime equations even after this projection. These contributions generate the interaction vertices of the unfolded equations for the spacetime one-form $\omega(y,\bar y|x)$ and zero-form $C(y,\bar y|x)$, which take the general form \cite{Didenko:2018fgx}
\begin{align}
\dd_x\omega+\omega\star\omega &=\mathcal V(\omega,\omega,C)+\mathcal V(\omega,\omega,C,C)+\cdots~, 
\label{Spacetime-omega}
\\
\dd_x C+\omega\star C-C\star\pi(\omega)&=\Upsilon(\omega,C,C)+\Upsilon(\omega,C,C,C)+\cdots~. 
\label{Spacetime-C}
\end{align}
Here, ${\cal V}$ and $\Upsilon$ denote the interaction vertices, whose explicit form depends on the homotopy prescription and the choice of field variables. The same unfolded structure also arises in alternative generating systems for higher-spin gravity \cite{Didenko:2022qga,Didenko:2026nag}.

On functions of the $Y$ oscillators alone, the star product reduces to the Moyal product, which we denote by $\ast$, 
\begin{align}
f\ast g =f\exp\left[i\epsilon^{\alpha\beta}\overleftarrow{\partial}_{\alpha}\overrightarrow{\partial}_{\beta}+i\epsilon^{\dalpha\dbeta}\overleftarrow{\bar\partial}_{{\dot\alpha}}\overrightarrow{\bar\partial}_{{\dot\beta}}\right]g~,\qquad \partial_\alpha := \frac{\partial}{\partial y^\alpha}~,\qquad \bar\partial_\dalpha := \frac{\partial}{\partial \by^\dalpha}~.
\end{align}

To make the field content explicit, we use the generating series
\begin{align}
    \omega(y,\by|x)={}&\sum_{m,n\geq 0}\frac{1}{m!n!}\omega_{\alpha(m)\dalpha(n)}y^{\alpha(m)}\by^{\dalpha(n)}~, \\ C(y,\by|x)={}&\sum_{m,n\geq 0}\frac{1}{m!n!}C_{\alpha(m)\dalpha(n)}y^{\alpha(m)}\by^{\dalpha(n)}~,
\end{align}
where the multispinor indices are completely symmetric, and the bosonic projection restricts the total oscillator degree $m+n$ to be even. 
The components of the one-form $\omega$ of total degree $m+n=2(s-1)$ describe the spin-$s$ gauge connection.
In contrast, the zero-form $C$ encodes the physical Weyl tensors and their unfolded descendants. In particular, the scalar is identified with $\phi(x) = C(0,0|x)$~, while a component $C_{\alpha(m)\dalpha(n)}$ carries helicity 
\begin{align}
    \lambda = \frac{m-n}{2}~.
\end{align}
%%%%%%%
The components with indices of only one type are the Weyl primaries, and those with both types are their unfolded descendants. The gravitational Weyl tensors of helicity $+2$ and $-2$ are then the purely undotted and purely dotted components
\begin{align}\label{WeylPrimaries}
C_{\alpha(4)}:=C_{\alpha(4)\dot\alpha(0)}~,\qquad \bar C_{\dot\alpha(4)}:=C_{\alpha(0)\dot\alpha(4)}~,
\end{align}
and, in the same way, the positive-helicity spin-four Weyl tensor is $C_{\alpha(8)}$. It will also be convenient to denote by $C_\lambda$ the helicity-$\lambda$ part of the zero-form, so that the negative-helicity gravitational primary reads $C_{-2}(0,\bar y|x)=\frac{1}{4!}\bar C_{\dot\alpha(4)}\bar y^{\dot\alpha(4)}$.

In general, the spacetime equations involve an infinite hierarchy of interaction vertices coupling fields of different spins. A remarkable simplification occurs in the chiral sector of higher-spin gravity. To study this sector, we shall consider the vertices ${\cal V}$ and $\Upsilon$ in \eqref{Spacetime-omega} and \eqref{Spacetime-C} obtained from the irregular generating system introduced in \cite{Didenko:2022qga, Didenko:2024zpd, Didenko:2026nag}. This formulation reproduces the lowest-order interactions of Vasiliev's theory, although the equivalence of the two systems at higher orders remains an open question.

Following Didenko and Korybut \cite{Didenko:2026apw}, we set $\eta=0$ and normalize $\bar\eta=1$, retaining only one of the two chiral families of interactions.
The key observation is that, in this sector, the expansion in powers of the zero-form terminates when the one-form is restricted to polynomials of degree at most two in $Y$.
Such a truncation is nontrivial, since higher-spin interactions generically source fields of arbitrarily high spin. Denoting the truncated connection by $\Omega$, the self-dual interaction vertices satisfy
\begin{align}
    {\cal V}(\Omega,\Omega,C^k) = 0~,\quad (k\geq 2)~, \qquad \Upsilon(\Omega,C^k)=0~,\quad (k\geq 3)~.
\end{align}
Remarkably, Didenko and Korybut \cite{Didenko:2026apw} showed that the resulting system remains Cartan integrable.

The surviving connection contains only the spin-one and spin-two gauge potentials and takes the form
\begin{align}\label{DKconnection}
    \Omega(y,\by|x)=iA_e-\frac{i}{4}\left( \omega^{\alpha\beta}y_\alpha y_\beta +\bar\omega^{\dot\alpha\dot\beta} \bar y_{\dot\alpha}\bar y_{\dot\beta} +2e^{\alpha\dot\beta} y_\alpha\bar y_{\dot\beta} \right)~, 
\end{align}
where $A_e$ is the Maxwell one-form, while $\omega^{\alpha\beta}$, $\bar\omega^{\dot\alpha\dot\beta}$ and $e^{\alpha\dot\beta}$ are the Lorentz connections
and vierbein of Cartan gravity.
The zero-form $C$, however, retains all helicities $\lambda\geq-2$, including an infinite tower of positive-helicity Weyl tensors \cite{Didenko:2026apw}.

Consequently, the only surviving interaction vertices are ${\cal V}(\Omega,\Omega,C)$ and $\Upsilon(\Omega,C,C)$, and using their explicit expressions \cite{Didenko:2026apw}, the spacetime equations \eqref{Spacetime-omega} and \eqref{Spacetime-C} reduce to
\begin{align}\label{DKeqConnection}
    \dd_x \Omega + \Omega \ast \Omega = -\frac{i}{2}e_\alpha{}^\dalpha \wedge e^{\alpha\dbeta}\bar\partial_\dalpha \bar\partial_\dbeta C(0,\by|x)~,
\end{align}
and
\begin{align}\label{DKeqScalar}
    D_\Omega C = -e^{\beta\dbeta}y_\beta \int_0^1 \dd\tau (1-\tau)[\bar\partial_\dbeta C(\tau y,\by|x) , C((1-\tau)y,\by|x)]_{\bar\ast}~,
\end{align}
where $D_\Omega C = \dd_x C + \Omega \ast C - C\ast \pi(\Omega)$ is the twisted-adjoint covariant derivative of the zero-form, and $\bar\ast$ denotes the barred Moyal product,
\begin{align}
    f\bar\ast g = f {\rm exp}\left[i\epsilon^{\dalpha\dbeta}\overleftarrow{\bar\partial}_\dalpha \overrightarrow{\bar\partial}_\dbeta \right]g~,
\end{align}
acting only on dotted spinors.

The graded Bianchi identities require
\begin{align}
    D_\Omega^{\rm ad} {\cal V} = 0~,\qquad D_\Omega \Upsilon = {\cal V}\ast C - C\ast \pi({\cal V})~,
\end{align}
where $D_\Omega^{\rm ad}$ denotes the adjoint covariant derivative. These identities were explicitly verified for the reduced interaction vertices in \cite{Didenko:2026apw}.
An important feature of this system is its triangular structure. The helicity sectors $-2\leq\lambda\leq0$ form a closed subsystem that can source fields of positive helicity, while the latter do not feed back into the lower-helicity equations.

It is important to distinguish the spin-two components of the master zero-form from the geometric Weyl tensor. While the negative-helicity component determines the nonvanishing Weyl curvature of the self-dual metric, the positive-helicity component does not enter the gravitational curvature equation. The latter may therefore be generated by the nonlinear zero-form interactions without spoiling the self-duality of the metric.

Henceforth, we set the AdS radius to unity and consistently truncate the Maxwell sector by setting $A_e=0$ and $C_{-1}=0$.
In this sector, the gravitational equations describe self-dual Einstein AdS geometries, while the nonlinear zero-form equation determines the scalar and the higher-helicity fields sourced by the gravitational Weyl tensor.
The closure of the scalar equation can be seen directly from the structure of the vertex in \eqref{DKeqScalar}. 
Since the vertex carries an explicit factor of $y_\alpha$ and the Moyal product acts only on dotted oscillators, its $(1,1)$ component, namely the term linear in both $y$ and $\by$, receives contributions only from the purely dotted components of both zero-forms.
With the Maxwell field switched off, these are $\phi$ and $\bar C_{\dot\alpha(4)}$. The scalar drops out of the Moyal commutator, leaving only the quadratic contraction of the gravitational Weyl tensor. Using the vierbein conventions of \autoref{App:GravBackground} and the relation between the quadratic spinor invariant and the geometric Weyl tensor given in \eqref{bCbCWsq}, we obtain
\begin{align}\label{Ecuacioncita}
     (\nabla^2+2)\phi =\frac16 \bar{C}_{\dalpha(4)}\bar C^{\dalpha(4)}= \frac{1}{24}W_{\mu\nu\rho\sigma}W^{\mu\nu\rho\sigma}~.
\end{align}

This simplification allows us to determine the scalar response directly from a self-dual Einstein background, without solving for the entire tower of higher-spin fields. In the following sections, we exploit this property to study a family of self-dual geometries with a squashed three-sphere at the conformal boundary and investigate their holographic interpretation.

%%%%%%%%%%%%%%%%%%%%%%%%%
%%%%%%%%%%%%%%%%%%%%%%%%%
%%%%%%%%%%%%%%%%%%%%%%%%%
%%%%%%%%%%%%%%%%%%%%%%%%%
%%%%%%%%%%%%%%%%%%%%%%%%%

\section{AdS Taub--NUT and the scalar response}\label{Sec:TNUT}
\subsection{Boundary squashing and its self-dual filling}

We now turn to the gravitational background on which we shall study the Didenko--Korybut system. 
We consider the Euclidean self-dual Taub--NUT-AdS family, which extends the Taub--NUT solution \cite{Taub:1950ez,Newman:1963yy} to a negative cosmological constant and whose regular self-dual branch was first obtained by Pedersen \cite{Pedersen:1986vup, Hitchin:1995hxv}. Its conformal boundary is a biaxially squashed three-sphere.
These geometries provide a smooth one-parameter deformation of Euclidean AdS$_4$, while preserving enough symmetry to make the scalar equation analytically tractable. They have also been extensively studied in the context of holography on squashed spheres, see for instance \cite{Dowker:1998pi,Chamblin:1998pz,Mann:1999pc,Emparan:1999pm,Birmingham:2001vd,Zoubos:2002cw,Clarkson:2002uj,Hartnoll:2005yc, Martelli:2011fw,Martelli:2012sz,Johnson:2014pwa,Johnson:2014xza, Bobev:2016sap,Bueno:2018yzo, Bordo:2019slw,Corral:2026ezo}.%

The three-sphere can be described as a Hopf fibration $S^1\hookrightarrow S^3 \to S^2$, with the circle fibre twisted over the two-sphere. In terms of the Euler angles $\theta\in [0,\pi]~, \varphi\in[0,2\pi]~,$ and $ \psi\in [0,4\pi]$~, the left-invariant $SU(2)$ one-forms
satisfying the Maurer--Cartan relations,
\begin{align}
\dd\sigma_i = -\frac12 \epsilon_{ijk}\sigma_j\wedge \sigma_k~,
\end{align}
read
\begin{align}
\sigma_1={}&\cos\psi \dd\theta +\sin\psi\sin\theta\dd\varphi~,\\   \sigma_2={}&-\sin\psi\dd\theta +\cos\psi\sin\theta\dd\varphi~,\\ \sigma_3={}&\dd\psi+\cos\theta\dd\varphi~.
\end{align}
The biaxially squashed three-sphere, also known as the Berger sphere, is equipped with the metric
\begin{align}
    \dd s^2 = \frac14\left(\sigma_1^2 + \sigma_2^2 + \nu \sigma_3^2\right)~,\qquad \nu>0~.
\end{align}
The parameter $\nu$ controls the relative size of the Hopf fibre. For $\nu=1$, the metric reduces to that of the unit round three-sphere, with isometry group $SO(4)$. For generic values of $\nu$, the symmetry is reduced to $SU(2)\times U(1)$, while the geometry remains homogeneous.

We shall parametrize the departure from the round sphere by $\nu = 1+\epsilon$~, so that $\epsilon=0$ corresponds to the undeformed geometry. In these conventions, the volume and scalar curvature are
\begin{align}
    {\rm Vol}_\nu = 2\pi^2\sqrt{\nu}~,\qquad R_\nu = 8 -2\nu~,
\end{align}
respectively. Although the squashed sphere is homogeneous, it is not conformally flat as it carries a nontrivial Cotton tensor for $\nu\neq 1$. 

The squashed three-sphere admits a natural four-dimensional filling in terms of Euclidean Taub--NUT-AdS geometries. These are asymptotically locally AdS solutions of the Einstein equations whose constant-radius hypersurfaces are themselves squashed three-spheres. In particular, they possess a regular self-dual branch that will provide the gravitational background for our higher-spin construction.
We consider four-dimensional Einstein gravity with negative cosmological constant, $R_{\mu\nu} = -3g_{\mu\nu}$, where the Euclidean Taub--NUT-AdS metric takes the form 
\begin{align}
    \dd s^2 = \frac{\dd r^2}{V(r)} + V(r)\left(\dd\tau + 2n\cos\theta \dd\varphi\right)^2 + (r^2-n^2)\left(\dd\theta^2 + \sin^2\theta\dd\varphi^2\right)~,
\end{align}
where $n>0$ is the NUT parameter, and
\begin{align}
    V(r) = \frac{1}{r^2-n^2}\left[r^4 + (1-6n^2)r^2-2Mr + n^2(1-3n^2)\right]~,
\end{align}
with $M$ the mass parameter of the solution. The geometry is naturally described as a circle fibration over a two-sphere, with the NUT parameter controlling the twisting of the fibre. The one-form $\dd \tau + 2n\cos\theta \dd\varphi$ is only locally defined, but its apparent singularities along the polar axes can be removed by working in overlapping coordinate patches. This requires the periodic identification $\tau \sim \tau +8\pi n$. 

For this geometry, the circle fibre and the transverse two-sphere collapse simultaneously at $r=n$. The fixed-point set of the Killing vector $\partial_\tau$ is therefore a single point, known as the nut \cite{Gibbons:1979xm}.
Regularity at the nut fixes $M=n(1-4n^2)$ by requiring
the numerator of $V(r)$ to vanish at $r=n$. The resulting
metric function automatically satisfies $V(n)=0$ and
$V'(n)=1/(2n)$, consistently with the periodicity of $\tau$.
Remarkably, this condition also selects the (anti-)self-dual Einstein branch, depending on the orientation. The metric function simplifies to
\begin{align}
    V(r) = \frac{r-n}{r+n}\left[1+(r-n)(r+3n)\right]~,
\end{align}
and the geometry is smooth for $r\geq n$ and has the topology of a four-ball. 

This background contains the Berger sphere at the conformal boundary. To see this, let us define $\tau = 2n\psi$, and then the metric can be expressed in terms of the $SU(2)$ one-forms as
\begin{align}
ds^2=\frac{\dd r^2}{V(r)} + (r^2-n^2)(\sigma_1^2+\sigma_2^2) + 4n^2V(r)\sigma_3^2~,
\end{align}
such that
\begin{align}
\lim_{r\to\infty}\frac{1}{4r^2}\dd s^2|_{r={\rm const}} = \frac14(\sigma_1^2+\sigma_2^2+4n^2\sigma_3^2)~,
\end{align}
and comparing with the Berger metric, we identify
\begin{align}
    \epsilon = 4n^2-1~.
\end{align}
Thus, the boundary squashing is directly controlled by the NUT parameter. The round-sphere limit corresponds to $n=\frac12$, for which $M=0$ and the bulk geometry reduces to Euclidean AdS$_4$. 
%
%%%%%%

For generic values of $n$, the geometric Weyl tensor is nonvanishing and has definite chirality. In the spinor orientation appropriate to the Didenko--Korybut system, its undotted component vanishes, while its dotted component determines the negative-helicity gravitational zero-form. In a principal spin frame, the latter takes the form
\begin{align}
    \bar{C}_{\dot 1\dot1\dot2\dot2} = \frac{2n\epsilon}{(r+n)^3}~,
\end{align}
while all other components follow from total symmetry or vanish in this frame. 
The gravitational Weyl curvature thus vanishes in the round-sphere limit and begins at linear order in $\epsilon$.
Using the standard spinor decomposition of the Weyl tensor, its quadratic invariant becomes (see \autoref{App:GravBackground} for details)
\begin{align}\label{WeylSq}
W_{\mu\nu\rho\sigma}W^{\mu\nu\rho\sigma}= \frac{96n^2\epsilon^2}{(r+n)^6}~.
\end{align}
Although the gravitational deformation begins at linear order in $\epsilon$, the source in the scalar equation is quadratic in the Weyl tensor and hence starts at order $\epsilon^2$.

\subsection{Exact scalar response}\label{SubSec:ExactScalarResp}
Having established the self-dual gravitational background, we now turn to the scalar sector of the Didenko--Korybut equations. As discussed in \autoref{Sec:SelfDualReduction}, the scalar $\phi$ obeys the sourced equation \eqref{Ecuacioncita}, which in the Taub--NUT self-dual background becomes
\begin{align}
    (\nabla^2 +2)\phi = \frac{4 n^2\epsilon^2}{(r+n)^6}~.
\end{align}
The source depends only on the radial coordinate, as expected from the $SU(2)\times U(1)$ symmetry of the background. We therefore look for solutions preserving the same symmetry with $\phi=\phi(r)$. 
Introducing the shifted radial coordinate $y := r-n >0$ and redefining the scalar $\Phi(y)=y\phi(y)$, the  equation simplifies to
\begin{align}
\frac{\dd}{\dd y} \left[ \left(1+y(y+4n)\right) \frac{\dd \Phi}{\dd y} \right]=\frac{4n^2\epsilon^2}{(y+2n)^5}~
\end{align}
which can be integrated directly. Requiring regularity at the nut, $\Phi(0)=0$, we obtain
\begin{align}\label{regphi}
    \phi(r) = \frac{c{\cal J}(r) - n^2 {\cal K}(r)}{r-n}~,
\end{align}
with $c$ an integration constant, and
\begin{align}
    {\cal J}(r) := \int^r_n \frac{\dd s}{(s+n)^2-\epsilon}~,\qquad {\cal K}(r) := {\cal J}(r) - \left(\frac{1}{2n}-\frac{1}{r+n}\right) - \frac{\epsilon}{3}\left(\frac{1}{8n^3}-\frac{1}{(r+n)^3}\right)~,
\end{align}
both vanishing at $r=n$, ensuring the regularity of \eqref{regphi} at the nut. The solution has an asymptotic expansion of the form\footnote{For the boundary metric introduced in the previous subsection, the Fefferman--Graham defining function behaves as $z=1/(2r)+{\cal O}(r^{-3})$. Thus, the corresponding scalar coefficients differ from $\phi_{(1)}$ and $\phi_{(2)}$ only by constant normalization factors, independent of the squashing parameter.}
\begin{align}
    \phi = \frac{\phi_{(1)}}{r} + \frac{\phi_{(2)}}{r^2}+\dots~,
\end{align}
consistent with the fact that the scalar field has a mass $m_\phi^2 = -2$, allowing the two familiar boundary quantizations with conformal dimensions $\Delta = 1$ and $\Delta=2$ \cite{Breitenlohner:1982jf, Klebanov:1999tb}. To extract the boundary data we evaluate the radial integrals at the conformal boundary, finding\footnote{Equivalently, $J(\nu)= \operatorname{arcsinh}(\sqrt{\nu-1})/\sqrt{\nu-1}$ for $\nu>1$ and $J(\nu)=\arcsin(\sqrt{1-\nu})/\sqrt{1-\nu}$ for $0<\nu<1$, with $J(1)=1$ by continuity.}
\begin{align}
J(\nu):={\cal J}(\infty) = {}_2F_1\left(\frac12,\frac12,\frac32;1-\nu\right)~,
\end{align}
and
\begin{align}
K(\nu):={\cal K}(\infty) = J(\nu) -\frac{1}{\sqrt{\nu}} - \frac{\nu-1}{3\nu^{\frac32}}~.
\end{align}
Expanding the regular scalar solution near the conformal boundary, we then find
\begin{align}
    \phi_{(1)} ={}& cJ(\nu) - \frac14 \nu K(\nu)~, \\ \phi_{(2)} ={}& n\phi_{(1)} - c~.
\end{align}

For the alternate quantization, corresponding to a boundary operator of dimension $\Delta =1$, we impose the source-free condition $\phi_{(2)}=0$. This fixes $c=n\phi_{(1)}$ and gives
\begin{align}\label{bulkphi1}
\phi_{(1)}(\nu)=\frac14\frac{\nu K(\nu)}{nJ(\nu)-1}, \qquad n=\frac{\sqrt{\nu}}2~.
\end{align}
For the standard quantization, corresponding to $\Delta=2$, the source-free condition is instead $\phi_{(1)}=0$, which gives
\begin{align}\label{bulkphi2}
\phi_{(2)}(\nu)=-\frac{\nu K(\nu)}{4J(\nu)}~.
\end{align}

These expressions determine the exact scalar responses of the regular self-dual Taub--NUT-AdS filling, whenever the corresponding boundary value problem is invertible, up to the overall normalization of the boundary operators.

To make contact with the round-sphere limit, we now expand these quantities in $\epsilon$. Since $K(\nu) = \frac{1}{5}\epsilon^2 - \frac{5}{14}\epsilon^3 + \dots$~, the two responses take the form
\begin{align}
\phi_{(1)} ={}&  -\frac{1}{10}\epsilon^2 \left[ 1-\frac{19}{42}\epsilon +{\cal O}(\epsilon^2)\right]~, \\ \phi_{(2)} ={}& -\frac{1}{20}\epsilon^2 \left[ 1-\frac{13}{21}\epsilon +{\cal O}(\epsilon^2)\right]~,
\end{align}
with both vanishing in the round-sphere limit $\epsilon=0$. 
In particular, defining for both cases
\begin{align}\label{phiDelta}
    \phi_{(\Delta)} = a_\Delta \epsilon^2\left[1+r_\Delta\epsilon + {\cal O}(\epsilon^2)\right]~,
\end{align}
we obtain
\begin{align}
    r_{\Delta=1} = -\frac{19}{42}~,\qquad r_{\Delta=2} = -\frac{13}{21}~,
\end{align}
and therefore
\begin{align}
    r_{\Delta=1}-r_{\Delta=2} = \frac16~.
\end{align}
%%%
While the individual coefficients depend on the nonlinear source of the scalar equation, their difference is determined entirely by the homogeneous scalar equation on the gravitational background, as we discuss later in \autoref{Sec:O(N)}.

These coefficients provide normalization-independent predictions of the Didenko--Korybut system. In the following sections, we shall compare them with the scalar response of the free and critical $O(N)$ vector models on the squashed three-sphere.

%%%%%%%%%%%%%%%%%%%%%%%%%
%%%%%%%%%%%%%%%%%%%%%%%%%
%%%%%%%%%%%%%%%%%%%%%%%%%
%%%%%%%%%%%%%%%%%%%%%%%%%
%%%%%%%%%%%%%%%%%%%%%%%%%
%%%%%%%%%%%%%%%%%%%%%%%%%

\section{$O(N)$ vector models on the squashed sphere}\label{Sec:O(N)}

We now consider the free and critical $O(N)$ vector models in the large-$N$ expansion \cite{Moshe:2003xn}, the latter describing the interacting infrared fixed point of the quartically deformed free theory.
In the conventional type-A higher-spin correspondence, the free and critical models are associated with the two admissible scalar quantizations, $\Delta=1$ and $\Delta=2$, respectively. Moreover, at leading order in the large-$N$ expansion, the Legendre transformation relating the two models mirrors the change of scalar boundary conditions in the bulk.

Although we do not expect either of these models to provide a complete holographic description of the self-dual Didenko--Korybut system, they offer a natural reference point for understanding how the restriction to the self-dual sector affects holographic observables. 
In particular, since the squashing deformation couples to the stress tensor, the scalar response probes mixed correlation functions of the scalar operator and the stress tensor. 
This allows us to distinguish features dictated by conformal symmetry and the choice of scalar quantization from those sensitive to the nonlinear interactions of the bulk theory.

The vector model on squashed spheres at large $N$ was previously investigated by Hartnoll and Kumar \cite{Hartnoll:2005yc}, particularly in connection with the thermodynamics of Taub--NUT-AdS geometries and the Klebanov--Polyakov correspondence.\footnote{Scalar deformations of both vector models on doubly squashed three-spheres were subsequently studied in \cite{Conti:2017pqc}.}
In this section, we determine the dependence of the scalar one-point functions and integrated two-point functions on the squashing parameter and compare them with the bulk calculation of \autoref{Sec:TNUT}.

\subsection{Spectrum of the conformal Laplacian}

Consider $N$ real scalar fields $\varphi^a$, with $a=1,\dots,N$, transforming in the fundamental representation of $O(N)$. Their conformally coupled kinetic term on the squashed three-sphere is governed by the operator
\begin{align}\label{ConfLapNu}
    {\cal L}_\nu =  -\nabla^2_\nu + \frac18 R_\nu  =  -\nabla^2_\nu +1 - \frac{\nu}{4}~,
\end{align}
where $\nabla_\nu^2$ is the Laplace--Beltrami operator associated with the Berger metric introduced in \autoref{Sec:TNUT}. 
%%%%%%%

The homogeneity of the squashed sphere allows us to determine the spectrum using the representation theory of $SU(2)$.\footnote{For $\nu\neq 1$, the squashing preserves the group manifold structure of $S^3\simeq SU(2)$, while reducing the isometry group to $SU(2)_L\times U(1)_R$, up to discrete identifications. The Wigner matrices thus provide a complete basis of scalar harmonics for all
$\nu>0$.} Indeed, in terms of the generators $J_i$ of $SU(2)_R$, satisfying $[J_i,J_j]=i\epsilon_{ijk}J^k$, the scalar Laplacian takes the form
\begin{align}
-\nabla^2_\nu=4\left(J_1^2+J_2^2+\frac{1}{\nu}J_3^2\right)=4\left[J^2+\left(\frac{1}{\nu}-1\right)J_3^2\right]~.
\end{align}
Thus, finding its spectrum amounts to diagonalizing the quadratic Casimir $J^2$ and $J_3$ simultaneously. To this end, we introduce the angular momentum eigenstates $\ket{j,m}$ satisfying
\begin{align}
J^2\ket{j,m}=j(j+1)\ket{j,m}~,\qquad J_3\ket{j,m}=m\ket{j,m}~,
\end{align}
with $j=0,\frac12,1,\ldots$ and $m=-j,\ldots,j$.
Since $S^3\simeq SU(2)$, we can use these states to construct a complete basis of scalar harmonics through the Wigner matrices
\begin{align}
    D^j_{mk}(U)=\bra{j,k}D^{(j)}(U)\ket{j,m}~,
    \qquad U\in SU(2)~,
\end{align}
where $D^{(j)}(U)$ is the spin-$j$ representation of $U$ and $k=-j,\ldots,j$ labels the magnetic quantum number associated with the left action of $SU(2)$. With this choice of indices, the right generators act as
\begin{align}
J^2D^j_{mk}=j(j+1)D^j_{mk}~,\qquad J_3D^j_{mk}=mD^j_{mk}~.
\end{align}
Then, using $R_\nu=8-2\nu$, we find that the conformal Laplacian is diagonal in this basis,
\begin{align}
    \left(-\nabla_\nu^2+\frac18 R_\nu\right)D^j_{mk}
    =E_{jm}(\nu)D^j_{mk}~,
\end{align}
with
\begin{align}
    E_{jm}(\nu)=4j(j+1)
    +4\left(\frac{1}{\nu}-1\right)m^2
    +1-\frac{\nu}{4}~.
\end{align}
We see that the squashing introduces a dependence on $m^2$, leaving states with opposite values of $m$ degenerate. The unbroken $SU(2)_L$ symmetry ensures that the eigenvalues remain independent of $k$, so each pair $(j,m)$ contributes $2j+1$ states. 
In the round-sphere limit, $\nu=1$, the dependence on $m$ disappears and we recover the familiar eigenvalues
and their degeneracies $d_j$,
\begin{align}
E_{jm}(1)=4j(j+1)+\frac34~,\qquad d_j=(2j+1)^2~.
\end{align}

Notice that the lowest eigenvalue, $E_{00}(\nu)=1-\nu/4$, vanishes at $\nu=4$. A similar phenomenon occurs in the bulk for the alternate quantization, although at a larger squashing, $\nu_\ast\simeq12.02$, determined by $nJ(\nu_\ast)=1$. Both values lie well outside the perturbative regime around the round sphere considered below.

Having determined the spectrum of the conformal Laplacian, we can now construct its Green's function. We define $G_\nu(x,x')$ as the inverse of ${\cal L}_\nu$, satisfying
\begin{align}
    {\cal L}_{\nu,x}G_\nu(x,x') = \frac{1}{\sqrt{g_\nu}}\delta^{(3)}(x-x')~,
\end{align}
with ${g_\nu}$ the determinant of the metric. The Green's function can be expressed in terms of the eigenfunctions of $\mathcal L_\nu$.
Normalizing the Wigner harmonics as
\begin{align}
    Y^j_{mk}(x) = \sqrt{\frac{2j+1}{{\rm Vol}_\nu}}D^j_{mk}(x)~,
\end{align}
such that
\begin{align}
\int_{S^3_\nu}\dd^3x\sqrt{g_\nu}Y^j_{mk}(x)\left(Y^{j'}_{m'k'}(x)\right)^\ast = \delta_{jj'}\delta_{mm'}\delta_{kk'}~,
\end{align}
the Green's function admits the spectral representation
\begin{align}
G_\nu(x,x') = \sum_{j=0,\frac12,\dots}\sum_{m,k=-j}^j E_{jm}^{-1}{Y^j_{mk}(x)\left(Y^j_{mk}(x')\right)^*}~.
\end{align}
Using the unitarity of the Wigner matrices, $\sum_k |D^j_{mk}(x)|^2=1$, the coincident limit, which determines the expectation value of the scalar bilinear in the free vector model, becomes
\begin{align}
    G_\nu(x,x) = \frac{1}{{\rm Vol}_\nu}\sum_{j,m}{(2j+1)}E_{jm}^{-1}~,
\end{align}
which is independent of $x$, as expected from the homogeneity of the background. 

The spectral sum, however, is ultraviolet divergent. This is the usual short-distance singularity of the Green's function when its two arguments coincide. To define a finite quantity, we adopt spectral zeta-function regularization \cite{Dowker:1975tf, Hawking:1976ja}. We introduce
\begin{align}
    Z_\nu(s) = \sum_{j,m}(2j+1)E_{jm}^{-s}~, 
\end{align}
which converges for sufficiently large $s$. In particular, since the eigenvalues grow quadratically with $j$, while the total number of states at fixed $j$ grows quadratically, the series converges for ${\rm Re}\,s > 3/2$. 
The function $Z_\nu(s)$ can then be analytically continued to other values of $s$. For the positive conformal Laplacian in a neighborhood of the round sphere, this continuation is regular at $s=1$, allowing us to define the renormalized coincident Green's function as
\begin{align}
G_\nu(x,x)\big|_{\rm{ren}}=\frac{Z_\nu(1)}{\rm{Vol}_\nu}~.
\end{align}

%%%%%%%%%%%%%%%%%%%%%%%%%
%%%%%%%%%%%%%%%%%%%%%%%%%
%%%%%%%%%%%%%%%%%%%%%%%%%
%%%%%%%%%%%%%%%%%%%%%%%%%
%%%%%%%%%%%%%%%%%%%%%%%%%
%%%%%%%%%%%%%%%%%%%%%%%%%

\subsection{Free vector model}

Let us now consider the free $O(N)$ vector model on the squashed sphere described by
\begin{align}
    S = \frac12 \int_{S^3_\nu}\dd^3x\sqrt{g_\nu}\varphi^a {\cal L}_\nu \varphi^a~,
\end{align}
where $a=1,\dots, N$ and ${\cal L}_\nu$ is the conformal Laplacian over the squashed three-sphere defined in \eqref{ConfLapNu}. 
The theory contains a scalar singlet operator ${\cal O}(x) = \varphi^a(x)\varphi^a(x)$~, of conformal dimension $\Delta=1$ at the free fixed point, which we compare with the bulk scalar in alternate quantization.
The propagator of the fundamental fields is given by
\begin{align}
    \langle \varphi^a(x)\varphi^b(x')\rangle_\nu = \delta^{ab}G_\nu(x,x')~.
\end{align}
Taking the renormalized coincident limit and summing over the $O(N)$ indices, we obtain
\begin{align}
    \langle {\cal O}(x)\rangle_\nu^{\rm free} = \left.N G_\nu(x,x)\right|_{\rm ren} = \frac{N Z_\nu(1)}{{\rm Vol}_\nu}~.
\end{align}
Thus, the scalar expectation value is position independent and entirely determined by the spectrum of the conformal Laplacian operator. 

We now expand the spectrum around the round sphere, $\nu=1$. 
Although the spectral zeta function is not known in a simple closed form for arbitrary squashing, its expansion around the round sphere can be obtained analytically. Recalling that $\nu=1+\epsilon$, the eigenvalues are expanded as
\begin{align}\label{Ejm}
    E_{jm}(1+\epsilon) = 4j(j+1) + \frac34 - \left(4m^2+\frac14\right)\epsilon + 4m^2\epsilon^2 - 4m^2\epsilon^3+{\cal O}(\epsilon^4)~.
\end{align}
Substituting this expansion into the spectral zeta function and performing the sums as described in \autoref{App:Zeta}, we obtain
\begin{align}\label{Z1exp}
    Z_{1+\epsilon}(1) = \frac{\pi^2}{40}\epsilon^2 + \left(\frac{173\pi^2}{280} -\frac{\pi^4}{16}\right)\epsilon^3+{\cal O}(\epsilon^4)~. 
\end{align}
On the round sphere, introducing $p=2j+1$, the spectral zeta function at $s=1$ can be evaluated directly by analytic continuation,
\begin{align}
    Z_1(1) = \zeta(0) + \frac14 \sum_{p=1}^\infty \frac{1}{p^2-\frac14} = 0~,
\end{align}
where we have used $\zeta(0)=-1/2$ and evaluated the remaining sum by telescoping. The renormalized coincident Green's function therefore vanishes on the round sphere.

Combining the expansion \eqref{Z1exp} with the volume factor, we obtain
\begin{align}
    \langle {\cal O}(x)\rangle_\nu^{\rm free} = \frac{N}{80}\epsilon^2\left[1+\left(\frac{339}{14}- \frac{5\pi^2}{2}\right)\epsilon\right]+{\cal O}(\epsilon^4)~.
\end{align}

Following the convention introduced for the bulk response in \eqref{phiDelta}, we define
\begin{align}
    \langle {\cal O}(x)\rangle^{\rm free}_{\nu} = a_{\rm free}\epsilon^2\left[1
    +r_{\rm free}\epsilon\right]+{\cal O}(\epsilon^4)~,
\end{align}
with 
\begin{align}
    a_{\rm free} = \frac{N}{80}~,\qquad r_{\rm free} = \frac{339}{14}- \frac{5\pi^2}{2}~,
\end{align}
which will provide us with a direct comparison with the alternate-quantization result of the Didenko--Korybut scalar in the forthcoming sections. 

%%%%%%%%%%%%%%%%%%%%%%%%%
%%%%%%%%%%%%%%%%%%%%%%%%%
%%%%%%%%%%%%%%%%%%%%%%%%%
%%%%%%%%%%%%%%%%%%%%%%%%%
%%%%%%%%%%%%%%%%%%%%%%%%%
%%%%%%%%%%%%%%%%%%%%%%%%%

\subsection{Critical vector model}

We now consider the interacting $O(N)$ vector model at its infrared fixed point. 
In three dimensions, the quartic interaction drives the renormalization group flow from the free theory to the critical $O(N)$ fixed point.
At leading order in $N$, it contains a scalar operator of dimension $\Delta=2$, which is identified with the bulk scalar in standard quantization \cite{Klebanov:2002ja}. At this fixed point, on a squashed sphere, the theory can be studied using a Hubbard--Stratonovich field \cite{Str57, Hubbard:1959ub}, following the approach of Hartnoll and Kumar \cite{Hartnoll:2005yc}. 
We begin with the action
\begin{align}
    S = \int_{S_\nu^3}\dd^3x \sqrt{g_\nu}\left[\frac12\varphi^a{\cal L}_\nu \varphi^a + \frac{g}{4N}\left(\varphi^a\varphi^a\right)^2 \right]~,
\end{align}
with $g>0$ the quartic coupling. Introducing an auxiliary scalar field $\sigma$, the action reads
\begin{align}
    S = \frac12\int_{S_\nu^3}\dd^3x\sqrt{g_\nu}\left[\varphi^a({\cal L}_\nu + \sigma)\varphi^a - \frac{N}{2g}\sigma^2 \right]~,
\end{align}
where the representation is understood with the appropriate integration contour, and formally eliminating $\sigma$ through its algebraic equation of motion reproduces the original quartic interaction. 

At fixed $\sigma$, the action is quadratic in the fundamental fields, such that integrating them out gives the effective action
\begin{align}
    S = \frac{N}{2}{\rm Tr}\, \log({\cal L}_\nu + \sigma) -\frac{N}{4g}\int_{S^3_\nu}\dd^3x \sqrt{g_\nu} \sigma^2~.
\end{align}

In the large-$N$ limit, the path integral is dominated by the stationary configurations of this effective action. 
To compare with the homogeneous bulk scalar, we restrict attention to symmetry-preserving saddles, $\sigma=\sigma_\nu$. The saddle-point equation then reads
\begin{align}\label{gapEq}
    \frac{1}{{\rm Vol}_\nu}{\rm Tr}\,({\cal L}_\nu + \sigma_\nu)^{-1} = \frac{\sigma_\nu}{g}~.
\end{align}
The left-hand side is the renormalized coincident Green's function, now evaluated with an effective mass shift $\sigma_\nu$. Thus, the interaction modifies the scalar spectrum self-consistently.

At the critical point, obtained by taking the strong-coupling limit $g\to\infty$, the gap equation \eqref{gapEq} reduces to
\begin{align}
    Z_\nu(1;\sigma_\nu) = 0~,
\end{align}
where we have introduced the shifted spectral zeta function 
\begin{align}
Z_\nu(s;\sigma)=\sum_{j=0,\frac12,\ldots}(2j+1)\sum_{m=-j}^{j}\left[E_{jm}(\nu)+\sigma\right]^{-s}~,
\end{align}
and we find the same type of gap equation as in \cite{Hartnoll:2005yc}. Since $Z_1(1)=0$, the gap equation admits the conformal saddle $\sigma_{\nu=1}=0$ on the round sphere.

For a small deformation $\nu=1+\epsilon$, we expand the gap equation around this solution as
\begin{align}
    0 = Z_\nu(1) -\sigma_\nu Z_\nu(2) + \sigma_\nu^2 Z_\nu(3)+\dots~.
\end{align}
Since $\sigma_\nu$ starts at quadratic order in $\epsilon$, the solution through cubic order is
\begin{align}
    \sigma_\nu = \frac{Z_\nu(1)}{Z_\nu(2)} + {\cal O}(\epsilon^4)~,
\end{align}
and using the spectral sums collected in \autoref{App:Zeta}, we obtain
\begin{align}
\sigma_{1+\epsilon} = \frac{\epsilon^2}{10}\left[ 1+\left(\frac{505}{21}-\frac{5\pi^2}{2}\right)\epsilon   \right]+{\cal O}(\epsilon^4)~,
\end{align}
which corresponds to the mass shift induced by the interactions at the large-$N$ critical saddle. 

At the critical point, the auxiliary field $\sigma$ becomes the scalar singlet of dimension $\Delta=2$. Choosing the normalization ${\cal O}_{\rm crit}=\sigma$,
we write
\begin{align}
    \langle {\cal O}(x)\rangle_\nu^{\rm crit} = a_{\rm crit}\epsilon^2\left[1+r_{\rm crit}\epsilon\right]+{\cal O}(\epsilon^4)~,
\end{align}
where
\begin{align}
    a_{\rm crit}=\frac{1}{10}~,\qquad r_{\rm crit} = \frac{505}{21}-\frac{5\pi^2}{2}~.
\end{align}
Interestingly, the relative cubic coefficients in the free and critical theories satisfy
\begin{align}
    r_{\rm free}-r_{\rm crit} = \frac16~,
\end{align}
exactly as in the bulk. Although both scalar one-point functions vanish on the round sphere, their responses to the squashing deformation differ. The relation between their relative cubic coefficients will provide a normalization-independent quantity to compare with the bulk scalar.

\subsection{Free energy and scalar response}

Besides the scalar one-point functions, the spectrum of the conformal Laplacian also determines the partition function on the squashed sphere. The corresponding Euclidean free energy is
\begin{align}
    F = -\log Z~,
\end{align}
and its dependence on the squashing parameter characterizes the response of the CFT to a deformation of the background metric.

Using the spectral functions defined above, the free energy for the free vector model reads
\begin{align}
    F_{\rm free}(\nu) = -\frac{N}{2}\left.\partial_s Z_\nu(s;0)\right|_{s=0}~,
\end{align}
such that on the round sphere this reduces to
\begin{align}
    F_{\rm free}(1) = N\left[\frac18\log 2 - \frac{3\zeta(3)}{16\pi^2}\right]~,
\end{align}
while expanding the spectral determinant around $\nu=1$ we obtain
\begin{align}
    F_{\rm free}(\nu) = F_{\rm free}(1) -\frac{N\pi^2}{64}\epsilon^2 + \frac{N\pi^2}{10080}\epsilon^3+{\cal O}(\epsilon^4)~.
\end{align}
These quadratic and cubic coefficients agree with the free conformal scalar results obtained in \cite{Bueno:2020odt}, while the quadratic one also follows from the perturbed-sphere effective action of \cite{Kolganov:2026ncl}.
The absence of a linear contribution reflects the stationarity of the round-sphere free energy, while the negative quadratic coefficient shows that the round sphere is a local maximum of the free energy within this family of geometries.

At leading order in $N$, the critical free energy is obtained by evaluating the spectral determinant at the saddle $\sigma_\nu$, 
\begin{align}
    F_{\rm crit}(\nu) = -\frac{N}{2}\left.\partial_s Z_\nu(s;\sigma_\nu)\right|_{s=0} + {\cal O}(N^0)~.
\end{align}
Since $\sigma_\nu = {\cal O}(\epsilon^2)$, expanding around the sphere yields
\begin{align}
    F_{\rm crit}(\nu) = F_{\rm free}(\nu) +\frac{N\pi^2}{1600}\epsilon^4\left[1+\left(\frac{1024}{21}-5\pi^2\right)\epsilon+{\cal O}(\epsilon^2)\right] + {\cal O}(N^0)~.
\end{align}
Thus, at leading order in $N$, the free and critical vector models have the same squashing expansion through cubic order. This is consistent with the fact that their stress-tensor two- and three-point functions coincide at this order in the large-$N$ expansion \cite{Petkou:1994ad}.

At the round-sphere point, the first difference between the two free energies arises from the fluctuations of the auxiliary field,
\begin{align}
    F_{\rm crit}(1) = F_{\rm free}(1) -\frac{\zeta(3)}{8\pi^2}+{\cal O}(N^{-1})~,
\end{align}
in agreement with \cite{Gubser:2002vv,Diaz:2007an, Klebanov:2011gs} and consistent with the $F$-theorem \cite{Jafferis:2011zi,Klebanov:2011gs}.

The spectral determinant also determines the response of the theory to a nonvanishing scalar source. In the free vector model, introducing a homogeneous source $J$ through the deformation
\begin{align}
    S \to S + \frac12\int_{S_\nu^3}\dd^3x\sqrt{g_\nu}J{\cal O}
\end{align}
amounts to shifting the eigenvalues of the conformal Laplacian by this new source. 
The scalar expectation value in the presence of the source is therefore given by 
\begin{align}
    \langle {\cal O}(x)\rangle_{\nu,J}^{\rm free} = \frac{NZ_\nu(1;J)}{{\rm Vol}_\nu}~,
\end{align}
and thus
\begin{align}
    \left.\frac{\partial}{\partial J}\langle {\cal O}(x)\rangle_{\nu,J}^{\rm free}\right|_{J=0} = -\frac{NZ_\nu(2)}{{\rm Vol}_\nu}~,
\end{align}
which is proportional to the integrated connected two-point function of the scalar operator. Expanding around the round sphere, we obtain
\begin{align}
    \left.\frac{\partial}{\partial J}\langle {\cal O}(x)\rangle_{\nu,J}^{\rm free}\right|_{J=0}=-\frac{N}{8}\left[1+\frac{\epsilon}{6} + \left(\frac{\pi^2}{4}-\frac{89}{40}\right)\epsilon^2\right]+{\cal O}(\epsilon^3)~.
\end{align}

Similarly, in the critical vector model, adding the term $-\frac{N}{2}J\sigma\mathrm{Vol}_\nu$ to the effective action for a homogeneous configuration modifies the gap
equation to
\begin{align}
Z_\nu(1;\sigma_\nu(J)) = J{\rm Vol}_\nu~.
\end{align}
Differentiating the gap equation with respect to $J$ and setting $J=0$, we obtain
\begin{align}
    \left.\frac{\partial}{\partial J}\sigma_\nu(J)\right|_{J=0} = -\frac{{\rm Vol}_\nu}{Z_\nu(2;\sigma_\nu)}~,
\end{align}
whose expansion near the round sphere reads
\begin{align}
  \left.\frac{\partial}{\partial J}\sigma_\nu(J)\right|_{J=0}=-8+\frac{4}{3}\epsilon +\left(2\pi^2-\frac{883}{45}\right)\epsilon^2+{\cal O}(\epsilon^3)~,   
\end{align}
where the critical response is understood with the spectral zeta function regularization prescription introduced above. 

While the dependence of the free energy on the squashing probes stress-tensor correlation functions, the scalar responses obtained here contain information about mixed correlation functions involving the scalar operator and the stress tensor. In particular, the quadratic dependence of the integrated scalar two-point functions on the squashing probes correlators of the form $\langle{\cal O}{\cal O} TT\rangle$, including the contact terms associated with the metric variation.
The leading squashing correction to scalar two-point functions at separated points was recently studied in \cite{Parmentier:2026aqh}.  

Having obtained the scalar responses in the free and critical vector models, we now compare them with the bulk results in alternate and standard quantization, respectively.
%%%%%%%%%%%%%%%%%%%%%%%%%
%%%%%%%%%%%%%%%%%%%%%%%%%
%%%%%%%%%%%%%%%%%%%%%%%%%
%%%%%%%%%%%%%%%%%%%%%%%%%
%%%%%%%%%%%%%%%%%%%%%%%%%
%%%%%%%%%%%%%%%%%%%%%%%%%

\subsection{Comparison with the bulk}

As previously discussed, the relative coefficients appearing in the squashing expansion are normalization independent.\footnote{These coefficients are also scheme independent. The only local counterterm that could shift the one-point functions is $\int\sqrt{g} JR$ for $\Delta=2$, and it contributes only at orders $\epsilon^0$ and $\epsilon^1$.} Comparing the free and critical vector models with the Didenko--Korybut system, we find
\begin{align}\label{difbulk}
r_{\rm free} - r_{\Delta=1} = r_{\rm crit} - r_{\Delta=2} = \frac{74}{3}-\frac{5\pi^2}{2}~.
\end{align}
The independence of this difference from the scalar quantization deserves some explanation.

On the bulk side, taking the ratio of the source-free scalar responses in \eqref{bulkphi1} and \eqref{bulkphi2}, we find
\begin{align}
    \frac{\phi_{(1)}}{\phi_{(2)}} = \frac{J(\nu)}{1-n J(\nu)} = 2\left[1+\frac{\epsilon}{6}+{\cal O}(\epsilon^2)\right]~.
\end{align}
Here, $\phi_{(1)}$ and $\phi_{(2)}$ are evaluated on the source-free solutions in alternate and standard quantization, respectively.
Notice that the dependence on the nonlinear source cancels in this ratio. The relative coefficient $1/6$ is therefore a geometrical property of the linear scalar equation on the Taub--NUT-AdS background, rather than a consequence of the particular higher-spin interactions.

On the CFT side, combining the free scalar one-point function with the critical gap equation gives
\begin{align}
    \frac{\langle {\cal O}(x)\rangle_\nu^{\rm free}}{N\sigma_\nu} = \frac{Z_\nu(2)}{{\rm Vol}_\nu}+{\cal O}(\epsilon^2)=\frac18\left[1+\frac{\epsilon}{6}+{\cal O}(\epsilon^2)\right]~.
\end{align}
Thus, in both cases, the relation between the scalar one-point functions is governed, at this order, by the integrated two-point function of the dimension-one scalar operator.

The appearance of the same relative coefficient can be understood from conformal covariance. 
The metric deformation induced by the squashing is $\delta g=\frac{\epsilon}{4}\sigma_3^2$. Its trace with respect to the round metric is $\epsilon$, so we can decompose it into a traceless deformation and a constant Weyl rescaling,
\begin{align}
    \delta g_{ij} = \epsilon h_{ij} + \frac{\epsilon}{3}g^{(0)}_{ij}~,\qquad g^{ij}_{(0)}h_{ij} = 0~.
\end{align}
By $SO(4)$ invariance of the round sphere, only the trace part contributes at linear order to the homogeneous integrated scalar two-point function. Under a constant Weyl rescaling $g_{ij}\to e^{2\omega}g_{ij}$, this two-point function scales as $e^{(3-2\Delta)\omega}$, where $\Delta$ is the dimension of the scalar operator. Since the trace part of the squashing corresponds to $\omega=\epsilon/6$, the integrated two-point function of the dimension-one scalar acquires a relative correction of $\epsilon/6$. Together with the Legendre-transform relation between the two quantizations \cite{Klebanov:1999tb, Witten:2001ua}, this explains why
\begin{align}
    r_{\Delta=1}-r_{\Delta=2} = r_{\rm free}-r_{\rm crit} = \frac16~.
\end{align}

Since the relative coefficient $1/6$ originates from the trace part of the metric deformation, it is natural to compare the scalar responses at fixed volume. 
Let us then introduce the fixed-volume representative of the boundary metric $\hat{g} = \nu^{-1/3}g$~, and parametrize the squashing by $u=\log \nu$, such that
\begin{align}
    \dd \hat{s}^2=\frac14\left[  e^{-\frac{u}{3}}(\sigma_1^2+\sigma_2^2) + e^\frac{2u}{3}\sigma_3^2 \right]~.
\end{align}
In this parametrization, the scalar one-point function is related to the one computed above through the Weyl transformation $\langle {\cal O}_\Delta\rangle_{\hat{g}} = \nu^{\Delta/6}\langle {\cal O}_\Delta\rangle_g$, which upon expanding gives
\begin{align}\label{GenFixVolOnePtFunc}
\langle\mathcal O_\Delta\rangle_{\widehat g}=a_\Delta u^2\left[1+\left(1+r_\Delta+\frac{\Delta}{6}\right)u+\mathcal O(u^2)\right]~.
\end{align}
As a consequence of the relation between the relative cubic coefficients derived above, the two quantizations now share the same coefficient. On the bulk side, we obtain
\begin{align}\label{FixedVolumeBulk}
1+r_{\Delta=1}+\frac16=1+r_{\Delta=2}+\frac13=\frac57~,
\end{align}
while for the free and critical vector models we find
\begin{align}\label{FixedVolumeBdry}
1+r_{\rm free}+\frac16=1+r_{\rm crit}+\frac13=\frac{533}{21}-\frac{5\pi^2}{2}~.
\end{align}
The two results are numerically close, $5/7\simeq 0.7143$ in the bulk and $533/21-5\pi^2/2\simeq 0.7069$ in the vector models. 
Interestingly, the expansion of the exact bulk solution around the round sphere has rational coefficients at every order, whereas terms of transcendental weight two already appear at cubic order in the vector models.
%%%%

We can also compare the integrated scalar two-point functions by using the relation between the asymptotic coefficients derived in \autoref{SubSec:ExactScalarResp}, which determines the response to a homogeneous scalar source at fixed boundary metric,\footnote{The same result follows, up to conventions, from the constant harmonic of the interior Dirichlet-to-Neumann operator in Eq.~(6.85) of \cite{Zoubos:2004qm}.}
\begin{align}\label{mixderivs}
\frac{\partial\phi_{(1)}}{\partial\phi_{(2)}}=\frac{J(\nu)}{nJ(\nu)-1}~,\qquad \frac{\partial\phi_{(2)}}{\partial\phi_{(1)}}=\frac{nJ(\nu)-1}{J(\nu)}~.
\end{align}
Under the holographic dictionary, these quantities are proportional to the integrated scalar two-point functions in the two quantizations. Expanding around the round sphere, we obtain
\begin{align}
\frac{\partial\phi_{(1)}}{\partial\phi_{(2)}}=-2\left[1+\frac{\epsilon}{6}-\frac{\epsilon^2}{360}+\mathcal O(\epsilon^3)\right]~,\qquad \frac{\partial\phi_{(2)}}{\partial\phi_{(1)}}=-\frac12\left[1-\frac{\epsilon}{6}+\frac{11}{360}\epsilon^2+\mathcal O(\epsilon^3)\right]~.
\end{align}

Comparing with the corresponding vector-model results obtained in  the previous subsection, we again find agreement at linear order in the squashing, as expected from conformal covariance. 
The difference at quadratic order is considerably larger. For instance, in alternate quantization the relative quadratic coefficient is $-1/360$ in the bulk, compared with $\pi^2/4-89/40$ in the free vector model.
These coefficients probe mixed four-point functions of the form $\langle\mathcal O\mathcal O TT\rangle$, together with the contact terms associated with the metric variation, and are therefore sensitive to the nonlinear interactions of the theory. 
In the fixed-volume representative introduced above, the linear corrections in both quantizations vanish, since they are precisely cancelled by the corresponding Weyl factors $\nu^{-1/6}$ and $\nu^{1/6}$.
%%%%%%%%
In this parametrization, the relative quadratic coefficient in alternate quantization is $1/15$ in the bulk, compared with $\pi^2/4-97/45$ in the free vector model.

%%%%%%%%%

An interesting difference between the bulk and boundary results concerns the dependence of the scalar two-point functions on the scalar source. Since the bulk scalar equation is linear at fixed gravitational background, the reciprocity relation
\begin{align}
    \frac{\partial\phi_{(1)}}{\partial\phi_{(2)}} \frac{\partial\phi_{(2)}}{\partial\phi_{(1)}}=1
\end{align}
holds even when the derivatives are evaluated at their respective source-free configurations. On the other hand, combining the corresponding results for the free and critical vector models, we obtain 
\begin{align}
    \frac{1}{N}\left(\frac{\partial}{\partial J} \langle {\cal O}(x)\rangle_{\nu,J}^{\rm free} \right)_{J=0}\left(\frac{\partial}{\partial J} \sigma_\nu(J) \right)_{J=0} = \frac{Z_\nu(2)}{Z_\nu(2;\sigma_\nu)} = 1 + \frac{\epsilon^2}{5}+{\cal O}(\epsilon^3)~.
\end{align}
The departure from unity originates from the nonvanishing critical saddle $\sigma_\nu$.\footnote{This does not contradict the Legendre-transform relation, since the two source-free configurations are not related by the Legendre transformation.} In particular, the relation $\partial_\sigma Z_\nu(2;\sigma)=-2Z_\nu(3;\sigma)$ connects this difference to the integrated scalar three-point function of the free theory, reflecting a nonlinear scalar response that is absent in \eqref{Ecuacioncita} at fixed gravitational background.

The scalar responses obtained here provide concrete predictions for a candidate boundary dual of the self-dual theory. Their differences with the conventional vector models also raise the question of which additional bulk interactions could modify these results in a parity-even completion. To address this question, we first examine the higher-spin curvatures generated by the squashing deformation.

%%%%%%%%%%%%%%%%%%%%%%%%%
%%%%%%%%%%%%%%%%%%%%%%%%%
%%%%%%%%%%%%%%%%%%%%%%%%%
%%%%%%%%%%%%%%%%%%%%%%%%%
%%%%%%%%%%%%%%%%%%%%%%%%%
%%%%%%%%%%%%%%%%%%%%%%%%%
\section{Higher-spin fields induced by the squashing}\label{Sec:InducedHSField}
So far, we have focused on the gravitational and scalar sectors of the Didenko--Korybut system. Recall, however, that although the master one-form is consistently truncated to spins one and two, the master zero-form retains an infinite tower of positive-helicity Weyl curvatures. These can therefore be generated by the nonlinear interactions of the zero-form even in the absence of the corresponding higher-spin gauge connections.

In this section, we investigate which of these curvatures are generated by the squashing deformation. Working within the self-dual system, we reconstruct the complete linearized gravitational zero-form and determine the positive-helicity Weyl curvatures induced at quadratic order in the squashing parameter. We then examine the implications of these results for the scalar response in a possible parity-even completion of the theory.
%%%
\subsection{Linearized gravitational zero-form}\label{SubSec:LinGrav}

As discussed in \autoref{Sec:TNUT}, the self-dual gravitational Taub--NUT solution reduces to Euclidean AdS when $\nu=1$. Therefore, let us expand the master zero-form and the gravitational connection around the round solution as
\begin{align}
   \label{Cexp}  C ={}& C^{(1)} + C^{(2)}+ \dots~, \\ \label{Omegaexp} \Omega ={}& \Omega_{\rm AdS} + \Omega^{(1)} + \Omega^{(2)} + \dots~,
\end{align}
where $C^{(n)}$ and $\Omega^{(n)}$ are of order $\epsilon^n$. At linear order, the zero-form equations reduce to
\begin{align}
    D_0 C^{(1)} = 0~,
\end{align}
where $D_0$ is the twisted-adjoint derivative associated with the AdS background. At quadratic order, we obtain
\begin{align}\label{D0C2}
    D_0C^{(2)} = \Upsilon(\Omega_{\rm AdS},C^{(1)},C^{(1)}) - D_1 C^{(1)}~,
\end{align}
where $D_1$ denotes the first-order correction to the twisted-adjoint derivative. 
Since the gravitational connection is quadratic in the oscillators, its twisted-adjoint action preserves the difference between the undotted and dotted oscillator degrees. Consequently, the term $D_1C^{(1)}$ preserves the helicity of the initial gravitational zero-form, while the generation of new helicity components at quadratic order is governed by the interaction vertex $\Upsilon$. 

To evaluate this vertex, we need the complete linearized gravitational zero-form, including its unfolded descendants. We therefore introduce ball coordinates on Euclidean AdS, in which the metric takes the form
\begin{align}
    \dd s^2 = \frac{4\dd x^\mu \dd x_\mu}{(1-x^2)^2}~,\qquad x^2<1~.
\end{align}
Denoting the radial coordinate $t = \sqrt{x^2}$, we introduce $h=1-t^2$~, such that the origin $t=0$ corresponds to the nut in the round limit, while the conformal boundary lies at $t=1$. The relation with the radial coordinate introduced in \autoref{Sec:TNUT} is given by
\begin{align}
    r = \frac{1}{1-t^2}-\frac12~.
\end{align}
Consequently, the radial dependence of the gravitational Weyl tensor, which is proportional to $(r+n)^{-3}$, reduces at linear order to $h^3$.

Recall that the nonvanishing gravitational Weyl spinor belongs to the helicity $\lambda=-2$ module. Its unfolded completion is encoded in the zero-form
\begin{align}
    C^{(1)}(y,\by|x) = \sum_{m=0}^\infty \frac{1}{m!(m+4)!}C^{(1)}_{\alpha(m)\dalpha(m+4)}(x)y^{\alpha(m)}\by^{\dalpha(m+4)}~,
\end{align}
where all components of the expansion have the same helicity, since the difference between the undotted and dotted oscillator degrees is fixed.
At the nut, invariance under $SU(2)_L$ requires all components carrying undotted indices to vanish. In a spin frame adapted to the gravitational Weyl tensor, the initial data therefore take the form
\begin{align}
C^{(1)}(y,\bar y|0)=A(\bar y_{\dot 1}\bar y_{\dot 2})^2,\qquad A = \frac{\epsilon}{4}+{\cal O}(\epsilon^2)~.
\end{align}
The remaining components are determined by the linearized unfolded equation. To make this explicit, we introduce the coordinate bispinor $X^{\alpha\dalpha}=(x^0\mathbf{1}-ix^i\tau_i)^{\alpha\dalpha}$, where $\tau_i$ are the Pauli matrices.
Along a radial ray, an $SU(2)_L$ rotation brings $X^{\alpha\dalpha}$ to the form $t\delta^{\alpha\dalpha}$ without affecting the dotted polarization of the gravitational Weyl tensor.
In this frame, as shown in \autoref{App:GravBackground}, the radial component of the linearized unfolded equation becomes
\begin{align}\label{RadUnfold}
    (1-t^2)\partial_t C^{(1)} = \delta^{\alpha\dalpha}\left(\partial_\alpha\bar{\partial}_{\dalpha}  - y_\alpha\by_\dalpha\right)C^{(1)}~.
\end{align}
Motivated by the polynomial structure of the Weyl tensor at the nut, we consider the Gaussian ansatz \cite{Iazeolla:2011cb, Iazeolla:2017dxc}
\begin{align}
    C^{(1)} = f(t)(\by_{\dot 1}\by_{\dot 2})^2e^{-t\delta^{\alpha\dalpha}y_\alpha\by_{\dalpha}}~,
\end{align}
with $f(0)=A$. Substituting this ansatz into the radial unfolded equation and using the homogeneity of the quartic polynomial, we find
\begin{align}
    f(t) = A(1-t^2)^3~.
\end{align}
Restoring the covariant spinor dependence, the complete linearized gravitational zero-form is therefore given by
\begin{align}
    C^{(1)}(y,\by|x) = Ah^3(\by_{\dot 1}\by_{\dot 2})^2e^{-y^\alpha X_{\alpha\dalpha}\by^\dalpha}  = Ah^3(\by_{\dot 1}\by_{\dot 2})^2\sum_{m=0}^{\infty}
\frac{(-1)^m}{m!}
(yX\bar y)^m~.
\end{align}
Notice that the Gaussian factor does not introduce additional helicities. Indeed, in the second equality where we expanded the exponential, each term has $m$ undotted and $m+4$ dotted oscillators. The exponential thus encodes the unfolded descendants of the linearized gravitational Weyl tensor.
Finally, since the AdS master connection is flat, the linearized unfolded transport is path independent \cite{Iazeolla:2008ix,DeFilippi:2019jqq}. The solution obtained along radial rays therefore determines the complete unfolded zero-form from its initial data at the nut.
This expression will allow us to evaluate the quadratic higher-spin interaction directly at the level of the master zero-form.

%%%%%%%%%%%%%%%%%%%
%%%%%%%%%%%%%%%%%%%
%%%%%%%%%%%%%%%%%%%

\subsection{Nonlinear higher-spin curvatures and selection rules for the scalar response}\label{Subsec:NonlinearHSCurvatures}

Having obtained the complete linearized gravitational zero-form, we can now insert it into the quadratic vertex $\Upsilon(\Omega_{\rm AdS},C^{(1)},C^{(1)})$ to determine the fields generated at second order in the squashing parameter. 

Although the Gaussian solution contains infinitely many unfolded descendants, the structure of the vertex considerably restricts the helicities that can be generated by their interactions. Recall that every component of $C^{(1)}$ carries four more dotted than undotted oscillators. Considering two such components with $m$ and $n$ undotted oscillators, respectively, the explicit factor of $y_\alpha$ and the dotted derivative appearing in the vertex yield a polynomial of degree $m+n+1$ in the undotted oscillators and $m+n+7$ in the dotted ones. Each contraction in the dotted Moyal product further reduces the dotted degree by two. Thus, denoting the number of these contractions by $p$, the resulting helicity is given by
\begin{align}
\lambda_{\rm out}=\frac12\left[(m+n+1)-(m+n+7-2p)\right]=p-3~,
\end{align}
and since only odd contraction orders contribute to the barred Moyal commutator, the generated helicities are necessarily even. 

A further simplification follows from the particular form of the linearized gravitational zero-form. The two Gaussian factors entering the quadratic vertex have proportional dotted spinor arguments, whose mutual antisymmetric contraction vanishes, $(yX)_\dalpha (yX)^\dalpha = 0$, and then every nonvanishing Moyal contraction must involve at least one dotted oscillator from the quartic polynomial prefactors. 
Since these contain at most eight such oscillators in total, and only odd contraction orders contribute, the Moyal expansion terminates at $p=7$. The allowed helicities are therefore 
$\lambda_{\rm out} \in \{-2,0,2,4\}$. Besides the negative-helicity gravitational and scalar sectors studied in the previous sections, the nonlinear interaction generates positive-helicity spin-two and spin-four components. Their Weyl primaries are encoded in the purely undotted components of $C^{(2)}$ and originate from the fifth- and seventh-order Moyal contractions, respectively.
%%%%%%%%

Before solving the radial equations, let us consider the initial data at the nut. Since the nut is a fixed point of $SU(2)_L$, the zero-form evaluated there must be invariant under this group. In our conventions, $SU(2)_L$ acts on the undotted spinor indices.
Every positive-helicity component carries a nonzero number of symmetric undotted indices and hence transforms in a nontrivial representation of $SU(2)_L$. Invariance at the nut therefore requires
\begin{align}
C_{\lambda>0}^{(2)}(y,\bar y|0)=0~.
\end{align}
The consistency of the unfolded equations guarantees
that the quadratic source in \eqref{D0C2} is $D_0$-closed
when the linearized equations hold. Since $D_0^2=0$,
the radial integration with these initial data determines
the solution throughout the ball.

Away from the nut, the coordinate bispinor $X_{\alpha\dot\alpha}$ allows the construction of nonvanishing positive-helicity components compatible with the symmetry of the background.
Substituting the linearized gravitational zero-form into
the quadratic vertex and solving the corresponding radial equations with these initial conditions, we extract the positive-helicity Weyl primaries by setting $\bar y=0$,
\begin{align}
C^{(2)}_{+2}(y,0|x)={}&-\frac{2A^2}{105}(1-t^2)^3\left(21-35t^2+15t^4\right) \left(y^\alpha X_{\alpha\dot 1}\right)^2\left(y^\beta X_{\beta\dot 2}\right)^2~,
\\ \label{PositiveHelSpin4}
C^{(2)}_{+4}(y,0|x) ={}&-\frac{A^2}{630}(1-t^2)^5 \left(y^\alpha X_{\alpha\dot 1}\right)^4 \left(y^\beta X_{\beta\dot 2}\right)^4~,
\end{align}
where the details of the oscillator contractions and homotopy integrations are given in \autoref{App:Contractions}.
Both curvatures vanish at the nut as $X_{\alpha\dalpha} = {\cal O}(t)$ near the origin, and their asymptotic behaviour near the conformal boundary is
\begin{align}
C^{(2)}_{+2}=\mathcal O(h^3)~, \qquad C^{(2)}_{+4}=\mathcal O(h^5)~,
\end{align}
in agreement with the expected radial falloffs of the corresponding Weyl tensors.
%%%%%%

Notice that the generation of a positive-helicity spin-two component does not imply that the gravitational background ceases to be self-dual. In the self-dual theory, this component belongs to the master zero-form but does not enter the gravitational curvature equation. Similarly, the spin-four Weyl curvature is generated despite the absence of a corresponding gauge connection in the reduced theory.
Moreover, in the Didenko--Korybut system, the gravitational Weyl tensor is the only source for the scalar once the Maxwell field is set to zero. The spin-four sector in \eqref{PositiveHelSpin4} therefore leaves the solution of \autoref{Sec:TNUT} unchanged.

Up to this point, our analysis has been carried out entirely within the self-dual Didenko--Korybut system. We would now like to understand whether the induced higher-spin curvatures could modify the scalar response in a possible parity-even completion of the theory.
Neither the self-dual vertex nor its conjugate couples the induced spin-four curvature directly to the linearized gravitational zero-form in the scalar equation. In the parity-even theory, however, a corresponding spin-four connection could contribute through the twisted-adjoint derivative acting on $C^{(1)}$. Such a contribution would enter at cubic order in the squashing.

To examine this possibility, let us first consider the transformation properties of the induced curvatures under the isometries of the round background.
The traceless part of the gravitational deformation is invariant under $SU(2)_L$ and transforms in the $j=2$ representation of $SU(2)_R$.
Similarly, the induced spin-four curvature carries eight symmetric spinor indices and, through its contraction with $X_{\alpha\dot\alpha}$, transforms in the $j=4$ representation of $SU(2)_R$. The corresponding unfolded descendants preserve this representation content. 
Since the homogeneous scalar is an $SU(2)_R$ singlet,
a necessary condition for a quadratic combination of
two fields to contribute to its equation is that their
tensor product contain a singlet.\footnote{A totally symmetric spinor with $2j$ indices transforms in the spin-$j$ representation of $SU(2)$, of dimension $2j+1$. Labelling representations by $j$, the Clebsch--Gordan decomposition reads
\begin{align*}
j_1\otimes j_2 =\bigoplus_{j=|j_1-j_2|}^{j_1+j_2} j~.
\end{align*} Hence, a singlet occurs if and only if $j_1=j_2$.}
In the present case, 
\begin{align}
    4\otimes 2 = 2\oplus 3\oplus 4\oplus 5\oplus 6~,
\end{align}
which does not contain the trivial representation. 
Consequently, the $j=4$ component cannot contribute to the homogeneous scalar response at cubic order through its coupling to the linearized gravitational field.
This is in contrast with the induced spin-two curvature, since 
\begin{align}
    2\otimes 2 = 0\oplus 1\oplus 2\oplus 3\oplus 4~,
\end{align}
so that a contribution through gravitational backreaction is allowed by symmetry.

Although this selection rule excludes a direct contribution from the induced spin-four Weyl curvature, it does not immediately extend to the corresponding gauge connection in the parity-even theory. Indeed, the nonlinear one-form equations contain additional interactions that could source a spin-four connection transforming in the $j=2$ representation of $SU(2)_R$. To determine whether such contributions are generated, we must examine the quadratic interactions of the one-form sector of the higher-spin equations. 

\section{Towards parity-even higher-spin gravity}\label{Sec:BeyondSD}

The self-dual theory has allowed us to determine the scalar response exactly and to investigate the higher-spin curvatures generated by the squashing deformation. 
We would now like to explore how these results could be modified by the interactions of parity-even higher-spin gravity.
This is particularly relevant for the comparison with the free and critical vector models, where we found small deviations at higher orders in the squashing parameter.
We will now focus on the interactions that could modify the homogeneous scalar response at cubic order in $\epsilon$, rather than attempting to construct the complete solution of the parity-even higher-spin equations.

Since the equivalence between the irregular generating system and Vasiliev's theory has not been established at all orders, we regard the following analysis as an exploration of a possible parity-even completion. We assume that the relevant vertices can be compared in compatible perturbative field frames.
Beyond linear order, the identification of the master zero-form with the physical spacetime fields is sensitive to nonlinear field redefinitions and higher-spin gauge transformations. Our analysis therefore concerns the contributions generated by the interaction vertices in the chosen field frames, rather than a complete determination of the gauge-invariant boundary scalar response.

Let us first consider the nonlinear one-form equation derived by Gelfond and Vasiliev \cite{Gelfond:2017wrh} in its natural local form, specializing to the parity-even theory with $\eta=\bar\eta=1$.
Denoting by $\omega$ the fluctuation of the higher-spin connection around $\Omega_{\rm AdS}$, the equation reads, up to quadratic order in the fields,
\begin{align}
    D^{\rm ad}_0\omega +\omega \star \omega = L(C) + Q(C,\omega) + \Gamma^{\rm loc}_{\eta\bar\eta}(C,C)~,
\end{align}
where $L(C)$ is the linear curvature deformation relating the one-form sector to the Weyl zero-form, $Q(C,\omega)$ describes the mixed interaction between the zero-form and the gauge connection, and $\Gamma^{\rm loc}_{\eta\bar\eta}(C,C)$ contains the quadratic current interactions and vanishes in the chiral limit since it is proportional to $\eta\bar\eta$.
The relation between these interaction vertices and the corresponding Fronsdal currents has been investigated in \cite{Vasiliev:2016xui,Gelfond:2017wrh,Tatarenko:2024csa}. These results provide a useful starting point for understanding which interactions may modify the scalar response beyond the self-dual reduction.

Expanding the fields around AdS as in \eqref{Omegaexp}, we denote the background adjoint derivative by
\begin{align}
D_0^{\rm ad}\omega=\dd \omega+\Omega_{\rm AdS}\star\omega+\omega\star\Omega_{\rm AdS}~,
\end{align}
and the linearized one-form equation then reads
\begin{align}
    D_0^{\rm ad}\omega^{(1)} = L(C^{(1)})~. 
\end{align}
At second order, however, the quadratic interaction can source additional components of the higher-spin connection, and we find
\begin{align}
    D_0^{\rm ad}\omega^{(2)} = L(C^{(2)}) -\omega^{(1)}\star \omega^{(1)} + Q(C^{(1)},\omega^{(1)})+\Gamma^{\rm loc}_{\eta\bar\eta}(C^{(1)},C^{(1)})~. 
\end{align}
The first term relates the second-order connection to the induced Weyl curvatures, while the remaining terms depend entirely on the first-order gravitational fields. 
As we saw in 	\autoref{Subsec:NonlinearHSCurvatures}, the induced spin-four Weyl curvature cannot contribute directly to the homogeneous scalar. Nonetheless, the same need not hold for the spin-four connection as the quadratic one-form interactions could generate a component with $j=2$, whose coupling to the linearized gravitational zero-form is allowed by symmetry. We must therefore examine these interactions before extending our selection rule to the one-form sector.

Since the gravitational connection is quadratic in the oscillators, its star product with itself cannot generate the degree-six polynomial required for a spin-four connection. 
The same conclusion holds for the mixed interaction $Q(C^{(1)},\omega^{(1)})$, as follows from the degree-counting argument in \autoref{App:QuadInteractionSpin4}. It remains to determine whether the quadratic current can generate a spin-four component transforming in the $j=2$ representation of $SU(2)_R$.

An explicit evaluation of the quadratic current shows that its projection onto this component vanishes.
Since the induced spin-four Weyl curvature belongs to the $j=4$ representation, the selection rule also extends to the one-form sector, assuming a compatible identification of the nonlinear field frames and no independent spin-four excitations.
If the linearized identification of magnetic boundary data with higher-spin sources extends to this order, the purely positive-helicity spin-four curvature would require a compensating contribution to maintain vanishing spin-four sources. A correction in the same $j=4$ representation would leave the selection rule unchanged.
In the spin-two sector, however, the induced
positive-helicity curvature may affect the scalar
response indirectly through a correction to the
negative-helicity gravitational Weyl tensor.

In the parity-even theory, the identification of the spin-two zero-forms with the geometric Weyl tensor requires particular care.
Keeping the boundary Berger metric fixed also fixes its Cotton tensor, which is proportional to the magnetic part of the asymptotic Weyl tensor in Einstein gravity \cite{Leigh:2007wf, deHaro:2008gp,Ciambelli:2024kre}.
To illustrate how this condition could affect the scalar response, we consider the homogeneous part of the second-order gravitational correction, assuming that the linear identification between the master fields and the geometric Weyl tensor extends to this order.
Recall that the induced positive-helicity spin-two curvature behaves near the boundary as 
\begin{align}\label{NearBdryC2}
    C_{+2}^{(2)}(y,0|x) \sim -\frac{2A^2}{105}h^3(y^\alpha X_{\alpha \dot 1})^2(y^\beta X_{\beta \dot 2})^2~.
\end{align}
Although the complete second-order correction generally satisfies a sourced equation, its homogeneous part obeys the linearized Bianchi identity around AdS,
\begin{align}\label{LinBianchi}
    D^{\alpha\dalpha} \delta \bar{C}^{(2)}_{\dalpha\dbeta\dot\gamma\dot\delta} = 0~.
\end{align}
At fixed $t$, the $U(1)$ subgroup that leaves a point on the Berger orbit fixed selects a single weight-zero polarization of the dotted Weyl spinor. We may therefore write
\begin{align}
\delta\bar C^{(2)}_{\dot\alpha(4)}=k(t)\,\bar C^{(1)}_{\dot\alpha(4)}~,
\end{align}
and since $\bar C^{(1)}$ also satisfies the linearized Bianchi identity, substitution into \eqref{LinBianchi} gives
\begin{align}
    k'(t)(D^{\alpha\dalpha}t)\bar{C}^{(1)}_{\dalpha\dbeta\dot\gamma\dot\delta} = 0~.
\end{align}
As the radial covector is nonvanishing away from the nut and its associated bispinor is invertible,  we find that $k'(t)=0$. The homogeneous correction therefore has the same radial dependence as the linearized gravitational Weyl tensor throughout the bulk, which at this order is equivalent to a shift of the amplitude $A\to(1+k)A$.

Since the magnetic part of the geometric Weyl tensor is proportional to the difference between its two chiral components, keeping it fixed requires equal corrections to their asymptotic amplitudes. Assuming the same relative normalization and sign in the identification of the master zero-form polarizations with the geometric Weyl components, and neglecting additional sourced contributions, we obtain $kA=-2A^2/105$. Using $A=\epsilon/4$, the corresponding homogeneous correction to the negative-helicity gravitational zero-form reads
\begin{align}
\delta C^{(2)}_{-2}=-\frac{\epsilon}{210}C^{(1)}_{-2}~,
\end{align}
and because the scalar equation is sourced by the quadratic contraction of the negative-helicity Weyl tensor, this correction modifies the source at cubic order according to
\begin{align}
\bar C_{\dot\alpha(4)}\bar C^{\dot\alpha(4)}\longrightarrow\bar C_{\dot\alpha(4)}\bar C^{\dot\alpha(4)}-\frac{\epsilon}{105}\bar C^{(1)}_{\dot\alpha(4)}\bar C^{(1)\dot\alpha(4)}+\mathcal O(\epsilon^4)~.
\end{align}
By linearity of the scalar equation, this contribution shifts the relative cubic coefficient in both quantizations by the same amount,
\begin{align}
r_\Delta \longrightarrow r_\Delta-\frac{1}{105}~,
\end{align}
preserving the relation $r_{\Delta=1}-r_{\Delta=2}=1/6$. Interestingly, the magnitude of this correction is comparable to the discrepancy found in \eqref{difbulk}.

This estimate relies on the identification of the asymptotic Weyl components discussed above and includes only the homogeneous gravitational correction. Other interactions, including cubic zero-form vertices, enter at the same order in the squashing. Determining the full cubic coefficient requires accounting for these contributions and establishing the nonlinear relation between the master fields and the geometric variables.

%%%%%%%%%%%%%%%%%%%%%%%%%
%%%%%%%%%%%%%%%%%%%%%%%%%
%%%%%%%%%%%%%%%%%%%%%%%%%
%%%%%%%%%%%%%%%%%%%%%%%%%
%%%%%%%%%%%%%%%%%%%%%%%%%
%%%%%%%%%%%%%%%%%%%%%%%%%
\section{Conclusions}\label{Sec:Conclusions}
Self-dual reductions of higher-spin gravity provide an interesting setting in which to explore the interplay between higher-spin interactions and gravitational backgrounds.
In this work, we consider the Didenko--Korybut system \cite{Didenko:2026apw}, in which the gauge connections are consistently truncated to spins one and two, while the zero-form sector still contains an infinite tower of higher-spin degrees of freedom. Using the regular self-dual Taub--NUT-AdS filling, we show how squashing the conformal boundary excites some of these degrees of freedom. In this particularly simple geometry, the gravitational Weyl tensor sources a scalar field whose response we obtain in closed form for both admissible boundary quantizations.

This setup allows us to explore higher-spin holography beyond perturbations around the AdS vacuum. On the boundary side, the homogeneity of the squashed sphere makes it possible to perform an independent calculation in the free and critical $O(N)$ vector models at large $N$ \cite{Hartnoll:2005yc}.
Expanding around the round sphere, we find that the scalar one-point functions start at quadratic order in the squashing. At cubic order, the relative coefficients in the two admissible quantizations differ by $1/6$ in both the bulk and the vector models. This difference is fixed by conformal covariance and is therefore insensitive to the details of the interactions.
By keeping the volume fixed, we isolate the dependence on the shape of the sphere. Both quantizations then yield the same relative cubic coefficient within each theory, allowing for a direct comparison between the bulk and boundary results. We obtain $5/7$ in the self-dual theory and $533/21-5\pi^2/2$ in the vector models. Although these values are numerically close, the bulk coefficient is rational, whereas the boundary result involves transcendental numbers. Furthermore, the discrepancy is considerably larger for the integrated scalar two-point functions, already at quadratic order in the squashing.

To understand which interactions beyond the self-dual reduction could modify these results, we examine the higher-spin fields generated by the squashing.
At quadratic order, we obtain closed-form expressions for the positive-helicity spin-two and spin-four Weyl curvatures sourced by the gravitational deformation. The two curvatures transform differently under the isometries of the round sphere. While the spin-two curvature can combine with the linearized gravitational field to form a singlet, the spin-four curvature cannot.
This rules out a direct contribution from the induced spin-four curvature to the homogeneous scalar response at cubic order. Under the assumptions discussed in \autoref{Sec:BeyondSD}, this selection rule also extends to the spin-four gauge connection in parity-even higher-spin gravity.
The spin-two sector is more subtle. In the self-dual theory, the induced positive-helicity spin-two curvature does not enter the gravitational equations and therefore does not backreact on the background geometry. In the parity-even theory, however, both helicities contribute to the spacetime curvature. Keeping the boundary metric fixed may then require a compensating correction to the negative-helicity Weyl tensor, which in turn sources the scalar field.
Our estimate of the homogeneous contribution gives a correction to the relative cubic coefficient comparable in magnitude to the discrepancy with the vector models. Whether the full correction accounts for this discrepancy remains an interesting open question.
The squashed sphere thus provides a concrete setting in which to investigate the r\^ole of higher-order interactions in the type-A higher-spin duality.

It would also be interesting to extend the analysis to other known exact solutions of four-dimensional higher-spin gravity \cite{Iazeolla:2017dxc}. Of particular interest are the higher-spin generalizations of type D gravitational instantons constructed in \cite{Iazeolla:2007wt}, whose Weyl tensors share a similar algebraic structure with those obtained here. Generalized type D solutions admitting an interpretation in terms of higher-spin analogues of mass and NUT charges were also found in \cite{Iazeolla:2011cb}. This raises the question of whether the higher-spin fields induced by the squashing admit a similar characterization and how these charges are encoded in the boundary theory. 

A particularly intriguing question is whether self-dual higher-spin gravity admits a holographic dual of its own. A natural candidate is the chiral limit of Chern--Simons vector models \cite{Jain:2024bza,Aharony:2024nqs}. In the quasi-bosonic theory, the sextic coupling can be tuned to make the scalar three-point function vanish \cite{Jain:2024bza}. 
This is precisely what one would expect from the linearity of the bulk scalar equation on a fixed gravitational background, provided this property is preserved by the holographic dictionary, which is already subtle for $\Delta=1$ in type-A higher-spin gravity \cite{Giombi:2009wh}. 
As emphasized in \cite{Didenko:2017lsn}, the holographic interpretation of parity-breaking higher-spin theories may require nonlinear boundary conditions and a careful treatment of the bulk truncation.
In light of recent developments in self-dual holography \cite{Sharapov:2022faa,Skvortsov:2026gtq,Skvortsov:2026ofl, Sharma:2025ntb}, it would be interesting to explore whether the truncation of the gauge connections in the Didenko--Korybut reduction can be understood as a choice of boundary conditions restricting the independent higher-spin sources. 
Our results provide a concrete test of this proposal. A candidate boundary description should reproduce the fixed-volume cubic coefficient $5/7$ in both scalar quantizations. The integrated scalar two-point functions provide a further test, with normalized quadratic squashing coefficients $1/15$ and $-1/15$ in alternate and standard quantization, respectively.
%%%%

%
Another interesting direction would be to study the Didenko--Korybut reduction within the AKSZ-inspired \cite{Alexandrov:1995kv} action formulations of higher-spin gravities \cite{Buchbinder:2001bs,Fotopoulos:2008ka,Boulanger:2011dd,Boulanger:2012bj, Alkalaev:2013hta, Boulanger:2015uha,Boulanger:2015kfa,Bonezzi:2015igv,Bonezzi:2016ttk,Bonezzi:2017vha,Sharapov:2021drr, Basile:2026kyx}. In particular, the construction of \cite{Vasiliev:2012vf, Diaz:2024iuz, Diaz:2024kpr} (see \cite{Iazeolla:2025lwj} for a review), where four-dimensional higher-spin gravity and a three-dimensional conformal higher-spin theory arise as reductions of a common parent model, offers a possible setting for studying the boundary conditions of the self-dual sector. The gauge-invariant zero-form charges \cite{Colombo:2010fu, Sezgin:2011hq, Colombo:2012jx, Sezgin:2012ag, Didenko:2012tv} could also provide useful observables to evaluate on our solutions and further test their holographic interpretation.
%%%%

Finally, the flat-space limit of our construction is worth exploring in detail. The close relation between self-duality and chiral higher-spin gravity in flat space \cite{Ponomarev:2016lrm,Ponomarev:2017nrr} has motivated recent developments in higher-spin holography \cite{Ponomarev:2022ryp, Ponomarev:2022qkx, Serrani:2025oaw, Serrani:2026azw}, while self-dual gravity and its higher-spin extensions have also played a central r\^ole in the study of celestial symmetry algebras \cite{Guevara:2021abz, Adamo:2021lrv,Strominger:2021mtt,Bu:2022iak,Monteiro:2022xwq}. In this context, the self-dual Taub--NUT geometry provides a particularly interesting background beyond Minkowski spacetime \cite{Crawley:2023brz,Adamo:2023fbj,Bogna:2024gnt}. It would be interesting to determine whether the higher-spin fields obtained in the flat-space limit of our solution are related to the higher-spin generalization of Taub--NUT recently constructed in \cite{Skvortsov:2025ohi}. 

%%%%%%%%%%%%%%%%%%%%%%%%%
%%%%%%%%%%%%%%%%%%%%%%%%%
%%%%%%%%%%%%%%%%%%%%%%%%%
%%%%%%%%%%%%%%%%%%%%%%%%%
%%%%%%%%%%%%%%%%%%%%%%%%%
%%%%%%%%%%%%%%%%%%%%%%%%%
\section*{Acknowledgments}
The author would like to thank Cris Corral, Hern\'an Gonz\'alez, Carlo Iazeolla, Francisco Rojas, Per Sundell, and Mirian Tsulaia for discussions on related topics. 
This work is supported by FONDECYT Grant No. 3260880.
The author used ChatGPT (OpenAI) to assist with the drafting and revision of the manuscript and to cross-check selected calculations. The author takes full responsibility for the content of this work.

%%%%%%%%%%%%%%%%%%%%%%%%%
%%%%%%%%%%%%%%%%%%%%%%%%%
%%%%%%%%%%%%%%%%%%%%%%%%%
%%%%%%%%%%%%%%%%%%%%%%%%%
%%%%%%%%%%%%%%%%%%%%%%%%%
%%%%%%%%%%%%%%%%%%%%%%%%%
\begin{appendix}
\section{Weyl curvatures and scalar normalization}\label{App:GravBackground}

In this appendix, we provide the geometric ingredients used to describe the solution and establish the normalization of the gravitational source entering the scalar equation.
Introducing the orthonormal coframe
\begin{align}
    \vartheta^0={}&\frac{\dd r}{\sqrt{V(r)}}~,\\ \vartheta^{1} ={}& \sqrt{r^2-n^2}\sigma_1~, \\ \vartheta^{2} ={}& \sqrt{r^2-n^2}\sigma_2~, \\ \vartheta^{3} ={}& 2n\sqrt{V}\sigma_3~,
\end{align}
and using the Maurer--Cartan equations, we obtain
\begin{align}
\dd\vartheta^0={}&0~,\\ \dd\vartheta^1 ={}&\frac{r\sqrt V}{r^2-n^2} \vartheta^0\wedge\vartheta^1-\frac{1}{2n\sqrt V}\vartheta^2\wedge\vartheta^3~,\\ \dd\vartheta^2={}&\frac{r\sqrt V}{r^2-n^2}\vartheta^0\wedge\vartheta^2-\frac{1}{2n\sqrt V}\vartheta^3\wedge\vartheta^1~,\\ \dd\vartheta^3 ={}&\frac{V'}{2\sqrt V}\vartheta^0\wedge\vartheta^3-\frac{2n\sqrt V}{r^2-n^2}\vartheta^1\wedge\vartheta^2~,
\end{align}
where the prime denotes differentiation with respect to $r$. The spin connection follows from the torsion-free condition
\begin{align}
\dd\vartheta^a+\omega^a{}_b\wedge\vartheta^b=0~,
\end{align}
whose nonvanishing independent components are
\begin{align}
\omega^{10}={}&\frac{r\sqrt V}{r^2-n^2}\vartheta^1~,\\\omega^{20}={}&\frac{r\sqrt V}{r^2-n^2}\vartheta^2~,\\ \omega^{30}={}&\frac{V'}{2\sqrt V}\vartheta^3~,\\ \omega^{12}={}&\left(\frac{n\sqrt V}{r^2-n^2}-\frac{1}{2n\sqrt V}\right)\vartheta^3~,\\\omega^{13}={}&\frac{n\sqrt V}{r^2-n^2}\vartheta^2~,\\\omega^{23}={}&-\frac{n\sqrt V}{r^2-n^2}\vartheta^1~.
\end{align}

Since the background is Einstein with $R_{\mu\nu}=-3g_{\mu\nu}$, its Weyl curvature two-forms are obtained directly from $W^{ab} = \dd\omega^{ab}+\omega^a{}_c\wedge \omega^{cb} + \vartheta^{a}\wedge \vartheta^b$. 
Introducing the anti-self-dual two-forms
\begin{align}
\Sigma_i^-=\vartheta^0\wedge\vartheta_i-\frac12\epsilon_{ijk}\vartheta^j\wedge\vartheta^k~,
\end{align}
a direct evaluation gives
\begin{align}
W^{01}=\frac{n\epsilon}{(r+n)^3}\Sigma_1^-~,\qquad
W^{02}=\frac{n\epsilon}{(r+n)^3}\Sigma_2^-~,\qquad
W^{03}=-\frac{2n\epsilon}{(r+n)^3}\Sigma_3^-~,
\end{align}
with the remaining components satisfying $W^{ij}=-\epsilon^{ijk}W^{0k}$.
The Weyl tensor therefore has definite chirality, with its three nonvanishing eigenvalues proportional to $(1,1,-2)$, corresponding to a Petrov type D geometry and its quadratic invariant is then given by \eqref{WeylSq}.\footnote{For the Lorentzian counterparts of these geometries, the electric and magnetic components of the Weyl tensor are actually proportional. This property has been shown to imply the fact that no gravitons reach the conformal boundary \cite{Ciambelli:2024kre,Fernandez-Alvarez:2025qqx,Arenas-Henriquez:2025rpt, Diaz:2026zzp}.}
In spinor notation, the vierbein reads
\begin{align}\label{vierb}
e^{\alpha\dalpha}=\frac{i}{2}\left(\vartheta^0\mathbf{1}-i\vartheta^i\tau_i\right)^{\alpha\dot\alpha}~,
\end{align}
where $\tau_i$ are the Pauli matrices. We use $\varepsilon_{12}=\varepsilon_{\dot1\dot2}=1$ and $\varepsilon^{12}=\varepsilon^{\dot1\dot2}=-1$, with spinor indices raised and lowered according to $\xi^\alpha=\varepsilon^{\alpha\beta}\xi_\beta$ and $\xi_\alpha=\varepsilon_{\alpha\beta}\xi^\beta$, and similarly for dotted indices. 
With our choice of orientation, self-dual and anti-self-dual two-forms correspond to undotted and dotted spinors, respectively. Following \cite{Didenko:2026apw}, we refer to the sector with vanishing undotted Weyl spinor as self-dual gravity. 
For unit AdS radius, the gravitational curvature equations take the form
\begin{align}
    R_{\alpha\beta} - e_\alpha{}^{\dot\gamma} \wedge e_{\beta\dot\gamma} ={}& 0~, \\ \bar{R}_{\dalpha\dbeta} - e^\gamma{}_\dalpha \wedge e_{\gamma\dbeta} ={}& e_\rho{}^{\dot\gamma}\wedge e^{\rho \dot\delta}\bar{C}_{\dalpha\dbeta\dot\gamma\dot\delta}~.
\end{align}
The first equation establishes the vanishing of the undotted component of the geometric Weyl tensor. To determine the negative-helicity component of the master zero-form, we use $e_\rho{}^{\dot 1}\wedge e^{\rho\dot 2}= \frac{i}{2}\Sigma_3^-$, together with the spinorial curvature component
\begin{align}
    \bar{R}_{\dot 1 \dot 2} -e^\gamma{}_{\dot 1}\wedge e_{\gamma \dot 2} = \frac{2in\epsilon}{(r+n)^3}\Sigma_3^-~.
\end{align}
Comparing these two expressions, we obtain
\begin{align}
   \bar C_{\dot 1\dot 1 \dot 2 \dot 2} = \frac{2n\epsilon}{(r+n)^3}~,
\end{align}
with all other nonvanishing components obtained by permutations of the spinor indices. 

Using \eqref{WeylPrimaries}, the corresponding Weyl primary is
\begin{align}
    C_{-2}(0,\by|x) = \frac{1}{4!}\bar{C}_{\dalpha(4)}\by^{\dalpha(4)} = \frac{n\epsilon}{2(r+n)^3}(\by_{\dot 1}\by_{\dot 2})^2~,
\end{align}
and the quadratic spinor invariant reads
\begin{align}\label{bCbCWsq}
\bar{C}_{\dalpha(4)}\bar{C}^{\dalpha(4)} = \frac{24n^2\epsilon^2}{(r+n)^6} = \frac14 W_{\mu\nu\alpha\beta}W^{\mu\nu\alpha\beta}~.
\end{align}

To determine the normalization of the scalar equation, we extract the lowest components of the zero-form equation. In terms of the Lorentz-covariant derivative, it reads
\begin{align}\label{DCLorentz}
    DC=ie^{\alpha\dalpha}(y_\alpha \by_\dalpha - \partial_\alpha \bar\partial_\dalpha)C + \Upsilon(e,C,C)~.
\end{align}
Since the interaction vertex contains an explicit factor of $y_\alpha$, its oscillator-independent component vanishes, giving
\begin{align}
    \nabla_\mu\phi = -ie^{\alpha\dalpha}_\mu C_{\alpha\dalpha}~,
\end{align}
while the gravitational contribution to the equation for $C_{\alpha\dot\alpha}$ comes from the third-order contraction of the barred Moyal commutator. Using the Weyl primary obtained above we find
\begin{align}
\left.[\bar\partial_\dbeta C_{-2},C_{-2}]_{\bar\ast}\right|_{p=3} = \frac{i}{6}\by_\dbeta \bar{C}_{\dot\gamma(4)}\bar{C}^{\dot\gamma(4)}~,
\end{align}
which, together with the homotopy integral $\int_0^1 \dd\tau (1-\tau)=1/2$, gives
\begin{align}
\left.\Upsilon(e,C,C)\right|_{1,1} = -\frac{i}{12}e^{\alpha\dalpha}y_\alpha\by_\dalpha \bar{C}_{\dbeta(4)}\bar{C}^{\dbeta(4)}~.
\end{align}
Taking the divergence of the scalar gradient and using the vierbein normalization $g^{\mu\nu}e_\mu^{\alpha\dalpha}e_{\nu,\beta\dbeta} = -\frac12\delta^\alpha_\beta\delta^\dalpha_\dbeta$~, we then obtain\footnote{Here $\nabla^2$ denotes the geometric Laplacian. The normalization of the source also follows from the $m=1$ component of Eq.~(4.11) of \cite{Didenko:2026apw}, using $\bar C_{\dot\alpha\dot\gamma(3)}\bar C^{\dot\beta\dot\gamma(3)}=\frac12\delta_{\dot\alpha}^{\dot\beta}\bar C_{\dot\delta(4)}\bar C^{\dot\delta(4)}$.}
\begin{align}
    (\nabla^2+2)\phi = \frac{1}{6}\bar{C}_{\dalpha(4)}\bar{C}^{\dalpha(4)} = \frac{1}{24}W_{\mu\nu\rho\sigma}W^{\mu\nu\rho\sigma}~.
\end{align}

For completeness, let us also derive the radial unfolded equation used in \autoref{SubSec:LinGrav}. In the ball coordinates of Euclidean AdS, we choose the Cartesian orthonormal frame
\begin{align}
    \vartheta^\mu = \frac{2\dd x^\mu}{1-t^2}~,\qquad t^2=x^\mu x_\mu~,
\end{align}
and using \eqref{vierb}, the corresponding vierbein and torsion-free spin connection read
\begin{align}
    e^{\alpha\dalpha}=\frac{i\dd X^{\alpha\dalpha}}{1-t^2}~,\qquad \omega^{ab} = \frac{2}{1-t^2}(x^b\dd x^a- x^a\dd x^b)~.
\end{align}

%%%%
To relate this frame to the one introduced at the beginning of this appendix, we write $X^{\alpha\dot\alpha}=t\,U^{\alpha\dot\alpha}$, where $U\in SU(2)$ satisfies $U^{-1}\dd U=-\frac{i}{2}\sigma_i\tau_i$. It follows that
\begin{align}
\frac{i}{1-t^2}U^{-1}\dd X=\frac{i}{2}\left(\frac{2\dd t}{1-t^2}\mathbf{1}-i\frac{t}{1-t^2}\sigma_i\tau_i\right)~,
\end{align}
which reproduces \eqref{vierb} in the round-sphere limit. Since this $SU(2)_L$ rotation acts only on the undotted indices, it leaves the dotted polarization of the linearized gravitational Weyl tensor unchanged.
%%%%

Along a radial ray, $x^\mu=t n^\mu$, with $n^\mu$ a constant unit vector, the radial component of the spin connection vanishes. Choosing an $SU(2)_L$ frame in which $X^{\alpha\dot\alpha}=t\delta^{\alpha\dot\alpha}$, we thus obtain
\begin{align}
e_t^{\alpha\dalpha}=\frac{i}{1-t^2}\delta^{\alpha\dot\alpha}, \qquad D_t=\partial_t~.
\end{align}
The radial component of \eqref{DCLorentz} at linear order then reduces to
\begin{align}
(1-t^2)\partial_t C^{(1)}=\delta^{\alpha\dot\alpha}\left(\partial_\alpha\bar\partial_{\dot\alpha}-y_\alpha\bar y_{\dot\alpha}\right)C^{(1)}~,
\end{align}
which reproduces \eqref{RadUnfold}.

%%%%%%%%%%%%%%%%%%%%%%%%%
%%%%%%%%%%%%%%%%%%%%%%%%%
%%%%%%%%%%%%%%%%%%%%%%%%%
%%%%%%%%%%%%%%%%%%%%%%%%%
%%%%%%%%%%%%%%%%%%%%%%%%%
%%%%%%%%%%%%%%%%%%%%%%%%%

\section{Spectral zeta functions on the squashed sphere}\label{App:Zeta}

In this appendix, we provide the spectral identities used to obtain the perturbative expansions in \autoref{Sec:O(N)}. Introducing $p=2j+1$, the eigenvalues of the conformal Laplacian near the round sphere can be written as in \eqref{Ejm}. 

Expanding $E_{jm}^{-s}$ in powers of $\epsilon$, the sums over the magnetic quantum number can be performed using
\begin{align}
\frac1p\sum_m4m^2 ={}&\frac{p^2-1}{3}~,\\ \frac1p\sum_m16m^4 ={}&\frac{(p^2-1)(3p^2-7)}{15}~,\\ \frac1p\sum_m64m^6 ={}&\frac{(p^2-1)(3p^4-18p^2+31)}{21}~,
\end{align}
while the remaining sums over $p$ can be evaluated by analytic continuation of the Riemann zeta function and through the identity
\begin{align}
    S_1(a) := \sum_{p=1}^\infty \frac{1}{p^2-a^2} = \frac{1}{2a^2}-\frac{\pi}{2a}\cot \pi a~. 
\end{align}
The sums with higher powers of the denominator follow from the recurrence relation
\begin{align}
    S_{k+1}(a) = \frac{1}{2ka}\frac{\dd}{\dd a}S_k(a)~.
\end{align}

After performing the sums over $m$, it is convenient to express the remaining powers of $p$ in terms of the round-sphere eigenvalues $E_p=p^2-1/4$. In this way, each order in the squashing expansion can be written in terms of the round-sphere spectral zeta function. For instance, through quadratic order we obtain
\begin{align}
Z_{1+\epsilon}(s)
=\left[1+\frac{s}{3}\epsilon+\frac{s(3s-7)}{30}\epsilon^2\right]Z_1(s)+\frac{s(1-4s)}{20}\epsilon^2 Z_1(s+1)+\frac{s(s+1)}{8}\epsilon^2 Z_1(s+2)+\mathcal O(\epsilon^3)~.
\end{align}
The round-sphere sums can be evaluated directly using
\begin{align}
Z_1(k)=S_{k-1}\left(\frac12\right)+\frac14 S_k\left(\frac12\right),\qquad k\geq2~,
\end{align}
which gives
\begin{align}
Z_1(2)=Z_1(3)=\frac{\pi^2}{4},\qquad Z_1(4)=\frac{\pi^4}{12}-\frac{\pi^2}{2}~.
\end{align}
Proceeding similarly at cubic order and recalling that $Z_1(1)=0$, we find
\begin{align}
Z_{1+\epsilon}(1)={}&\frac{\pi^2}{40}\epsilon^2+\left(\frac{173\pi^2}{280}-\frac{\pi^4}{16}\right)\epsilon^3+{\cal O}(\epsilon^4)~,\\ Z_{1+\epsilon}(2) ={}&\frac{\pi^2}{4}+\frac{\pi^2}{6}\epsilon+\frac{\pi^2(15\pi^2-136)}{240}\epsilon^2+{\cal O}(\epsilon^3)~.
\end{align}

For the critical vector model, we expand the shifted spectral zeta function around $\sigma=0$ and evaluate it at the saddle $\sigma_\nu$, 
\begin{align}
Z_\nu(s;\sigma_\nu)=Z_\nu(s)-s\sigma_\nu Z_\nu(s+1) +{\cal O}(\sigma_\nu^2).
\end{align}
Since $\sigma_\nu={\cal O}(\epsilon^2)$, the above spectral sums are sufficient to determine both scalar one-point functions through cubic order and their integrated two-point functions through quadratic order.

Finally, performing the same expansion for general $s$, analytically continuing to $s=0$ and differentiating with respect to $s$, we obtain
\begin{align}
\left.\partial_s Z_{1+\epsilon}(s)\right|_{s=0}=\left.\partial_s Z_1(s)\right|_{s=0}+\frac{\pi^2}{32}\epsilon^2 -\frac{\pi^2}{5040}\epsilon^3 +\mathcal O(\epsilon^4)~,
\end{align}
which determines the squashing dependence of the free energy discussed in \autoref{Sec:O(N)}.

%%%%%%%%%%%%%%%%%%%%%%%%%
%%%%%%%%%%%%%%%%%%%%%%%%%
%%%%%%%%%%%%%%%%%%%%%%%%%
%%%%%%%%%%%%%%%%%%%%%%%%%
%%%%%%%%%%%%%%%%%%%%%%%%%
%%%%%%%%%%%%%%%%%%%%%%%%%
\section{Quadratic higher-spin curvatures}\label{App:Contractions}

In this appendix, we derive the positive-helicity Weyl curvatures generated by the quadratic interaction in the zero-form equation. Along a radial ray, where $X_{\alpha\dalpha}=t\delta_{\alpha\dalpha}$, the linearized gravitational zero-form reads
\begin{align}
C^{(1)} = Ah^3(\by_{\dot 1}\by_{\dot 2})^2e^{-tq}~,\qquad q:=y_1\by_{\dot 1} + y_2\by_{\dot 2}~.
\end{align}
As discussed in \autoref{Sec:InducedHSField}, the induced positive-helicity spin-two and spin-four curvatures originate from the fifth- and seventh-order contractions, respectively.
%%%%%
To evaluate these contractions, we introduce independent dotted oscillators $\bar u$ and $\bar v$, and define
\begin{align}
P(\bar u)=(\bar u_{\dot1}\bar u_{\dot2})^2~,\qquad\mathcal D_{\bar u}=\delta^{\alpha\dot\alpha}y_\alpha\frac{\partial}{\partial\bar u^{\dot\alpha}}~.
\end{align}
Factoring out the Gaussian dependence, we obtain the conjugated Moyal contraction operator
\begin{align}
\mathcal P_\tau= \epsilon^{\dot\alpha\dot\beta} \frac{\partial}{\partial\bar u^{\dot\alpha}} \frac{\partial}{\partial\bar v^{\dot\beta}} +t(1-\tau)\mathcal D_{\bar u} -t\tau\mathcal D_{\bar v}~,
\end{align}
where the mutual contraction of the two Gaussian factors vanishes by antisymmetry,
the contribution of an odd number $p$ of contractions is therefore given by
\begin{align}
h\Upsilon_t^{[p]} =-\frac{2i^{p+1}}{p!}A^2h^6e^{-tq} \int_0^1 d\tau\,(1-\tau)\left.\mathcal P_\tau^p\big[\mathcal D_{\bar u}P(\bar u)P(\bar v)\big]\right|_{\bar u=\bar v=\bar y}~.
\end{align}
In particular, for $p=7$, only the terms involving seven derivatives of the polynomial prefactors survive. Using ${\cal D}_{\bar u}^4P(\bar u)=24y_1^2y_2^2$, we then obtain
\begin{align}
h\Upsilon_t^{[5]}={}& A^2h^6y_1^2y_2^2e^{-tq} \left(-\frac85t^3+\frac23t^4q -\frac{2}{35}t^5q^2\right)~,\\ h\Upsilon_t^{[7]}={}& -8A^2h^6t^7y_1^4y_2^4e^{-tq} \int_0^1d\tau\,\tau^4(1-\tau)^4 =-\frac{4}{315}A^2h^6t^7
y_1^4y_2^4e^{-tq}~,
\end{align}
where the superscript $[p]$ denotes the number of Moyal contractions.
For the spin-two sector, the polynomial dependence of the source motivates the ansatz
\begin{align}
C_{+2}^{(2)}=A^2y_1^2y_2^2e^{-tq}
\left[f_0(t)+f_1(t)q+f_2(t)q^2\right]~.
\end{align}

Substituting this expression into the radial unfolded equation and collecting equal powers of $q$, we obtain
\begin{align}
hf_2'+10tf_2={}&-\frac{2}{35}h^6t^5~,\\
hf_1'+8tf_1={}&14f_2+\frac23h^6t^4~,\\
hf_0'+6tf_0={}&6f_1-\frac85h^6t^3~.
\end{align}
As discussed in \autoref{Subsec:NonlinearHSCurvatures}, invariance under $SU(2)_L$ requires vanishing positive-helicity initial data at the nut, and thus we can integrate the system directly using $f_0(0)=f_1(0)=f_2(0)=0$, yielding
\begin{align}
    f_0= -\frac{2}{105}h^3t^4\left(21-35t^2+15t^4\right)~,\qquad f_1=\frac{2}{105}h^4t^5(7-6t^2)~,\qquad f_2 =-\frac{1}{105}h^5t^6~.
\end{align}
Setting $\bar y=0$ and restoring the Cartesian spinor dependence, we recover the induced spin-two Weyl primary
\begin{align}
C_{+2}^{(2)}(y,0|x)=-\frac{2A^2}{105}h^3(21-35t^2+15t^4)(y^\alpha X_{\alpha\dot1})^2(y^\beta X_{\beta\dot2})^2~.
\end{align}
The spin-four sector is simpler, since the polynomial multiplying the Gaussian in the source is independent of the dotted oscillators. We may therefore consider the ansatz
\begin{align}
C_{+4}^{(2)}=A^2y_1^4y_2^4e^{-tq}f(t)~.
\end{align}
Substituting this ansatz into the radial unfolded equation, we obtain
\begin{align}
    hf' + 10tf =-\frac{4}{315}h^6t^7~,
\end{align}
which, upon imposing the initial condition $f(0)=0$, yields
\begin{align}
f(t)=-\frac1{630}h^5t^8~,
\end{align}
and hence the spin-four Weyl primary reads
\begin{align}
C_{+4}^{(2)}(y,0|x)={}-\frac{A^2}{630}h^5(y^\alpha X_{\alpha\dot1})^4(y^\beta X_{\beta\dot2})^4~.
\end{align}

%%%%%%%%%%%%%%%%%%%%%%%%%
%%%%%%%%%%%%%%%%%%%%%%%%%
%%%%%%%%%%%%%%%%%%%%%%%%%
%%%%%%%%%%%%%%%%%%%%%%%%%
%%%%%%%%%%%%%%%%%%%%%%%%%
%%%%%%%%%%%%%%%%%%%%%%%%%
\section{Quadratic one-form interactions in the spin-four sector}\label{App:QuadInteractionSpin4}

In this appendix, we examine the quadratic interactions appearing in the one-form equation derived by Gelfond and Vasiliev \cite{Gelfond:2017wrh} (see \cite{Vasiliev:2016xui, Misuna:2017bjb, Sezgin:2017jgm} for discussions).
We consider only the spin-four sector transforming in the $j=2$ representation of $SU(2)_R$, whose coupling to the linearized gravitational zero-form could contribute to the homogeneous scalar response.
Consider first the mixed interaction $Q(C^{(1)},\omega^{(1)})$. The linearized gravitational zero-form contains components of oscillator degrees $(m,m+4)$, while the gravitational connection contains components of degrees $(n,2-n)$, with $n=0,1,2$. In the holomorphic part of the vertex, the undotted contractions require $m+1\leq n$, leaving $n-m-1$ undotted oscillators and at most $m+5-n$ dotted oscillators. Consequently, the total oscillator degree is at most $4$, while in the antiholomorphic part, the corresponding condition is $m+5\leq 2-n$, which cannot be satisfied. Since the spin-four connection has oscillator degree six, we find that the mixed vertex cannot source a spin-four connection. 

Let us now consider the local quadratic current of \cite{Gelfond:2017wrh}, which takes the form
\begin{align}\label{GammaVertex}
\Gamma^{\rm loc}_{\eta\bar\eta}(J)=\frac{i}{8}\eta\bar\eta\int \dd\mu(\tau)\Big[&\bar H^{\dot\alpha\dot\beta}\bar\partial_{\dot\alpha}\bar\partial_{\dot\beta}e^{i\tau_3\bar\partial_{1\dot\gamma}\bar\partial_2^{\dot\gamma}}J(\tau_1y,-\tau_2y,\tau_4\tau_2\bar y,-\tau_4\tau_1\bar y;K) \nonumber \\{}&+H^{\alpha\beta}\partial_\alpha\partial_\beta e^{i\tau_3\partial_{1\gamma}\partial_2^\gamma}J(\tau_4\tau_1y,-\tau_4\tau_2y,\tau_2\bar y,-\tau_1\bar y;K)\Big]~,
\end{align}
where
\begin{align}
\dd\mu(\tau)=\frac{d^4\tau}{\tau_4^2}
\delta(1-\tau_3-\tau_4)\delta'(1-\tau_1-\tau_2)\theta(\tau_1)\theta(\tau_2)\theta(\tau_3)\theta(\tau_4)~,
\end{align}
and $H^{\alpha\beta}$ and $\bar H^{\dot\alpha\dot\beta}$ denote the chiral vierbein bilinears. The quadratic current is defined as
\begin{align}
J(Y^1,Y^2;K)=C^{(1)}(Y^1;K)C^{(1)}(Y^2;K)~,
\end{align}
where $K=(k,\bar k)$ denotes the outer Klein operators. The internal derivatives act on the independent spinor arguments of the current before their identification, following the Klein-operator conventions of \cite{Gelfond:2017wrh}.
Since the physical zero-forms are linear in the outer Klein operators, moving $\bar{k}$ from the first factor through the second zero-form reverses its dotted argument according to
\begin{align}
\bar k C(y,\bar y|x)=C(y,-\bar y|x)\bar k~.
\end{align}
For bosonic zero-forms, the action of $k$ is equivalent to that of $\bar{k}$, since $C(-y,\bar y|x)=C(y,-\bar y|x)$.

%%%%%%%%
Let us first consider the contribution involving dotted contractions. Introducing independent dotted spinor arguments $\bar u$ and $\bar v$, and taking into account the action of the outer Klein operators, the oscillator dependence of the quadratic current takes the form
\begin{align}
J\propto (\bar u_{\dot1}\bar u_{\dot2})^2(\bar v_{\dot1}\bar v_{\dot2})^2e^{-yX(\tau_1\bar u-\tau_2\bar v)}~,
\end{align}
where the action of $\bar k$ reverses the sign of the second dotted argument in the $\bar H$ contribution of \eqref{GammaVertex}, such that after performing the internal contractions we evaluate
\begin{align}
\bar u=\tau_4\tau_2\bar y~, \qquad \bar v=\tau_4\tau_1\bar y~.
\end{align}
It is therefore convenient to introduce the variables
\begin{align}
\bar w=\bar u+\bar v~, \qquad \bar d=\tau_1\bar u-\tau_2\bar v~,
\end{align}
such that $\bar d=0$ at the evaluation point. 
Since each gravitational polarization is a homogeneous polynomial of degree four, the spin-$j$ component of their product contains $(4-j)$ antisymmetric contractions between the two sets of spinor variables. In particular, the $j=2$ component is proportional to $(\bar u_{\dot\alpha}\bar v^{\dot\alpha})^2$.
Using
\begin{align}
\bar u_{\dot\alpha}\bar v^{\dot\alpha}
=-\frac{\bar w_{\dot\alpha}\bar d^{\dot\alpha}}
{\tau_1+\tau_2},
\end{align}
we find that, at order $N$ in the Gaussian expansion, the $j=2$ component of the current contains at least $N+2$ powers of $\bar d$.
Since each internal contraction removes two oscillators and the external derivatives remove another two, the resulting oscillator degree is $8+2N-2p-2$, where $p$ denotes the number of internal contractions. The restriction to the spin-four sector therefore requires $p=N$.
In terms of the new variables, the contraction operator reads
\begin{align}
\epsilon^{\dot\alpha\dot\beta} \frac{\partial}{\partial\bar u^{\dot\alpha}} \frac{\partial}{\partial\bar v^{\dot\beta}} ={}&-(\tau_1+\tau_2)\epsilon^{\dot\alpha\dot\beta}\frac{\partial}{\partial\bar w^{\dot\alpha}}\frac{\partial}{\partial\bar d^{\dot\beta}}~.
\end{align}

Thus, each contraction can remove at most one power of $\bar d$. After projecting to spin four by performing $N$ contractions, the current still contains at least two powers of $\bar d$ and therefore vanishes at the evaluation point. Since the external derivatives act on the common oscillator and preserve the condition $\bar d=0$, the dotted-contraction contribution vanishes in the $j=2$ sector.
%%%%%%%%

In the undotted contribution, the internal derivatives act only on the Gaussian factors. The resulting spinors are proportional to $(X\bar y)_\alpha$, so their antisymmetric contraction vanishes,$\epsilon^{\alpha\beta}(X\bar y)_\alpha(X\bar y)_\beta=0$.

In the absence of internal contractions, the two Gaussian factors cancel, leaving a polynomial independent of the undotted oscillators, which is annihilated by the external derivatives. Combining both contributions, we obtain
\begin{align}
\left.\Gamma^{\rm loc}_{\eta\bar\eta}(C^{(1)},C^{(1)})\right|_{s=4,\,j=2}=0~.
\end{align}

Together with the oscillator-degree counting discussed above, this establishes that none of the explicit quadratic interactions in the one-form equation sources a spin-four connection in the $j=2$ sector.

%%%%%%%%%%%%%%%%%%%%%%%%%
%%%%%%%%%%%%%%%%%%%%%%%%%
%%%%%%%%%%%%%%%%%%%%%%%%%
%%%%%%%%%%%%%%%%%%%%%%%%%
%%%%%%%%%%%%%%%%%%%%%%%%%
%%%%%%%%%%%%%%%%%%%%%%%%%
\end{appendix}

%%%%BIBLIOGRAPHY%%%%%%%%%
\bibliographystyle{JHEP}
\bibliography{biblio.bib}
%%%%%%%%%%%%%%%%%%%%%%%%%

\end{document}